 \documentclass[twocolumn]{aastex631}

\shorttitle{V1405 Cas}
\shortauthors{Kato and Hachisu}

\begin{document}

\title{Metamorphic Novae II. V1405 Cas - Mass Ejection Mechanism 
}


\author[0000-0002-8522-8033]{Mariko Kato}
\affil{Department of Astronomy, Keio University,
Hiyoshi, Kouhoku-ku, Yokohama 223-8521, Japan}
\email{mariko.kato@hc.st.keio.ac.jp}

\author[0000-0002-0884-7404]{Izumi Hachisu}
\affil{Department of Earth Science and Astronomy,
College of Arts and Sciences, The University of Tokyo,
3-8-1 Komaba, Meguro-ku, Tokyo 153-8902, Japan}




.


\begin{abstract}
We identified the slow nova V1405 Cas to be a member of the metamorphic nova
class, 
in addition to HR Del, V723 Cas, V5558 Sgr,
and Gaia22alz.  In our metamorphic nova theory, a nova outburst begins 
from a static evolution, but through a violent relaxation phase,
it eventually metamorphoses into a wind evolution. 
We found the observational evidence of mass loss mechanism  
in the literature, i.e., constant color $B-V$ that suggests 
free-free emission spectrum, anti-correlation between the optical 
brightness and wind velocity, detection of gamma-rays and hard X-rays 
only after the prominent optical peak, and 
correlation with the angular size of the source and optical brightness. 
All of these are consistent with the emergence of optically thick winds
from the nova photosphere. 
We conclude that the driving force of the mass loss is 
continuum-radiation-pressure-gradient in the deep inside of the photosphere. 
A shock naturally arises far outside the nova photosphere. 
A shock itself is not a main contributor to the nova luminosity but
a resultant phenomenon.  We discuss another working hypothesis of
multiple outflows and delayed mass ejection,
to which we find less supports by the observational data.  
\end{abstract}





\section{Introduction}
\label{sec_introduction}

\begin{deluxetable*}{lclllllll}
\tabletypesize{\scriptsize}
\tablecaption{Properties of metamorphic novae \tablenotemark{a}  
\label{table_novae}}
\tablehead{\colhead{Object} &
\colhead{Outburst year}&
\colhead{$(m-M)_V$}&
\colhead{$E(B-V)$}&
\colhead{$d$} &
\colhead{$M_{\rm WD}$} &
\colhead{$P_{\rm orb}$} &
\colhead{reference\tablenotemark{b}} \\
\colhead{ }&
\colhead{ } &
\colhead{ }&
\colhead{ }&
\colhead{(kpc)} &
\colhead{($M_\sun$)}&
\colhead{(day)}
}
\startdata
Gaia22alz   & 2022 & 17.35 & 0.9 & 8.15 &$\sim 0.6$ & 1.437 & 1\\
V723 Cas & 1995 & 14.0  & 0.35 & 3.85  &$\sim 0.6$ & 0.693 &2\\
HR Del    & 1967 & 10.4 & 0.15   & 0.97 & $\sim 0.6$ & 0.214 &2\\
V5558 Sgr & 2007 & 13.9 & 0.7 & 2.2 &$\sim 0.6$ & 0.186 &3\\
V1405 Cas & 2021 & 12.7 & 0.5 & 1.7  & $\sim 0.6$ & 0.188 & this work\\
\enddata
\tablenotetext{a}{ From left to right, the object
name, outburst year, distance modulus in the $V$ band $(m-M)_V$,
extinction $E(B-V)$, distance $d$, estimated WD mass $M_{\rm WD}$,
orbital period $P_{\rm orb}$, and reference for each distance modulus.}
\tablenotetext{b}{reference for the distance modulus,
1: \citet{kat26gaia22alz}, 2: \citet{hac15k}, 3: \citet{hac16k}
}
%
%
%
\end{deluxetable*}

\begin{figure}
\epsscale{1.05}
\plotone{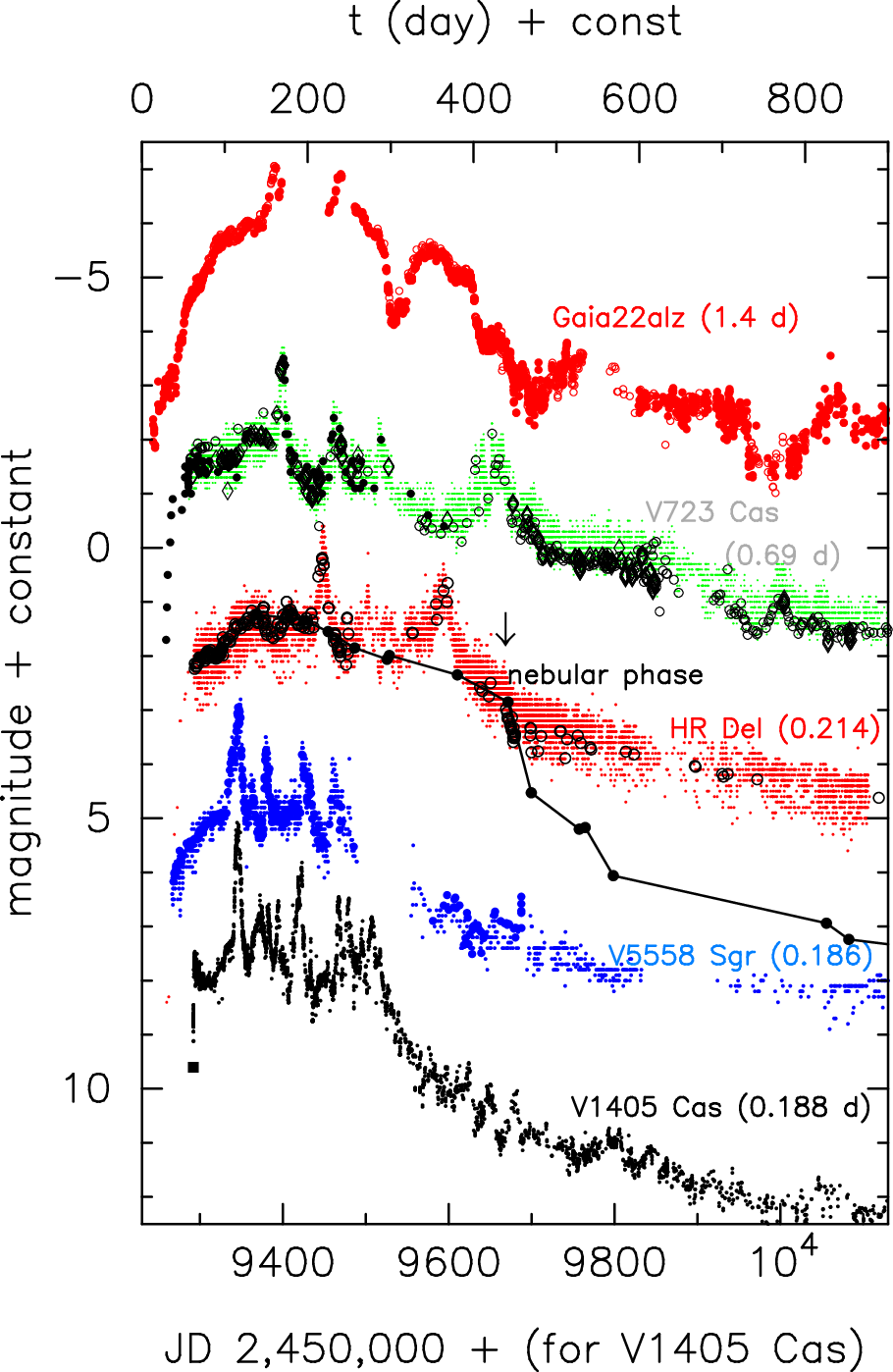}
\caption{
Comparison among the five metamorphic novae, HR Del, V723 Cas, V5558 Sgr, 
Gaia22alz, and V1405 Cas.  The data of the first four novae are the same as
those in Figure 3 of \citet{kat26gaia22alz} while the data of V1405 Cas are
described in Figure \ref{light.Ne}.
The first large filled black square of V1405 Cas
indicates the discovery magnitude. 
The filled black circles connected by black lines indicate 
the continuum-only light curve of HR Del \citep{dre77}.  
See \citet{kat26gaia22alz} for more details. 
}\label{5novae}
\end{figure}

A nova is a thermonuclear runaway event that occurs on an accreting
white dwarf (WD) in a binary
\citep[e.g.,][]{spa78, sio79, nar80, ibe82, pri95, taj15sn}.
The hydrogen-rich envelope on
the WD brightens and then expands to a giant star size.
Massive winds emerge from the WD photosphere and most of the envelope mass
is blown in the winds.
The optical brightness soon reaches maximum and then decays quickly
in a timescale of months to years. 
In several slow novae, however, massive mass loss by winds does not occur,
so they show a long-lasted (several years) flat peak 
\citep[see, e.g., ][]{kat26gaia22alz}. 

Some novae show a hybrid property between a normal
(massive wind mass loss) nova and a flat peak (no massive wind mass loss)
nova.  \citet{kat26gaia22alz} demonstrated that four these novae 
HR Del, V723 Cas, V5558 Sgr, and Gaia22alz show remarkable similarities 
in their light curves, spectral evolutions, mass ejections,
and binary natures.  \citet{kat26gaia22alz} dubbed them ``metamorphic novae.'' 

Figure \ref{5novae} shows light curves of a new comer to 
the metamorphic nova class, V1405 Cas, and the above four novae.
In the present paper, we discuss that V1405 Cas shares many properties 
with the other metamorphic novae, and also clarify the mass 
ejection mechanism in the multi-peak phase of the metamorphic novae.

\citet{kat26gaia22alz} summarized the main properties of the metamorphic
novae as follows:\\
\begin{itemize}
\item[(1)] Strong similarity in the optical $V$ light curves:
After a smooth rising, it shows a large amplitude variation phase of 
$\Delta V \sim $2 mag around the mean level of $M_V\sim -5.5$ mag 
that lasts a few hundred days.
\item[(2)] Strong similarity in the spectral evolution:
the spectra show no indication of wind mass loss in the rising phase 
while demonstrate massive wind mass loss in the decay phase 
with P Cygni profiles similar to those of classical novae.
\item[(3)] The orbital period is shorter than a few days.
\item[(4)] The WD mass is as low as $\sim 0.6~M_\sun$.
\end{itemize}

From the theoretical point of view, the metamorphic novae started
its outburst evolution from a static evolution and changed
to a steady-wind evolution.
During the transition phase, its envelope is totally restructured, 
which corresponds to the large amplitude variation phase \citep{kat11drag}. 
In other words, the metamorphic novae show similar properties to the flat
peak novae in the rising phase, whereas they show resemblance to classical
novae in the decay phase.  \citet{kat26gaia22alz} showed
that the early rising phase of the metamorphic novae 
is the same as that of the flat peak novae.  Their mutual relations among
classical novae, flat peak novae, and metamorphic novae
are shown in Figure 2 of \citet{kat26gaia22alz}.

The requirement (1) above is similar to the J-class defined by
\citet{str10}. The J-class includes the two metamorphic novae 
HR Del and V723 Cas. For the other J-class members, however,
we do not have enough data to know whether they
satisfy all the requirements of (1)-(4) or not.
We have discussed the relation
between the J class novae and our metamorphic novae in the first
paper of this series \citep{kat26gaia22alz}.



Recently, \citet{tag23} and \citet{ayd26} presented series of spectra 
of V1405 Cas over the first 200 days, which bring us a chance of 
quantitative study for the metamorphic transition phase and 
acceleration mechanism of mass ejection (massive winds). 
Also the gamma-ray detection \citep{bus21,ayd26} added useful 
information to confirm the wind acceleration mechanism. 





This paper is organized as follows.
In Section \ref{section_v1405cas}, we summarize observational
properties of V1405 Cas, which are very similar to 
HR Del, V723 Cas, V5558 Sgr, and Gaia22alz, and we show that 
V1405 Cas satisfies the requirements for metamorphic novae (1)-(4)
listed above. 
In Section \ref{section_obs}, we examine the spectral evolution of V1405 Cas
and the other properties that are closely related with the wind
acceleration in V1405 Cas. 
Section \ref{section_shock} describes the shock properties in V1405 Cas.
In Section \ref{sec_obs.evidence}, we summarize the observational properties
of mass ejection in V1405 Cas. In Section \ref{section_theory},
we provide a theoretical interpretation on the characteristic properties
from the view point of optically thick winds.
Section \ref{section_Aydi} summarizes the differences between 
our interpretation and the working hypothesis presented by \citet{ayd26}. 
Conclusions follow in Section
\ref{section_conclusion}.



\section{V1405 Cas 2021}
\label{section_v1405cas}


V1405 Cas  was discovered by Yuji Nakamura at 9.6 mag (unfiltered $V$)
on UT 2021 March 18.424 \citep[$=$JD 2459291.924, the large filled black
square in Figure \ref{5novae}; ][]{nai21}.
Table \ref{table_novae} lists the basic parameters of V1405 Cas.  


\subsection{Distance and Reddening}
\label{sec_distancemodulus}

\begin{figure}
\epsscale{1.15}
\plotone{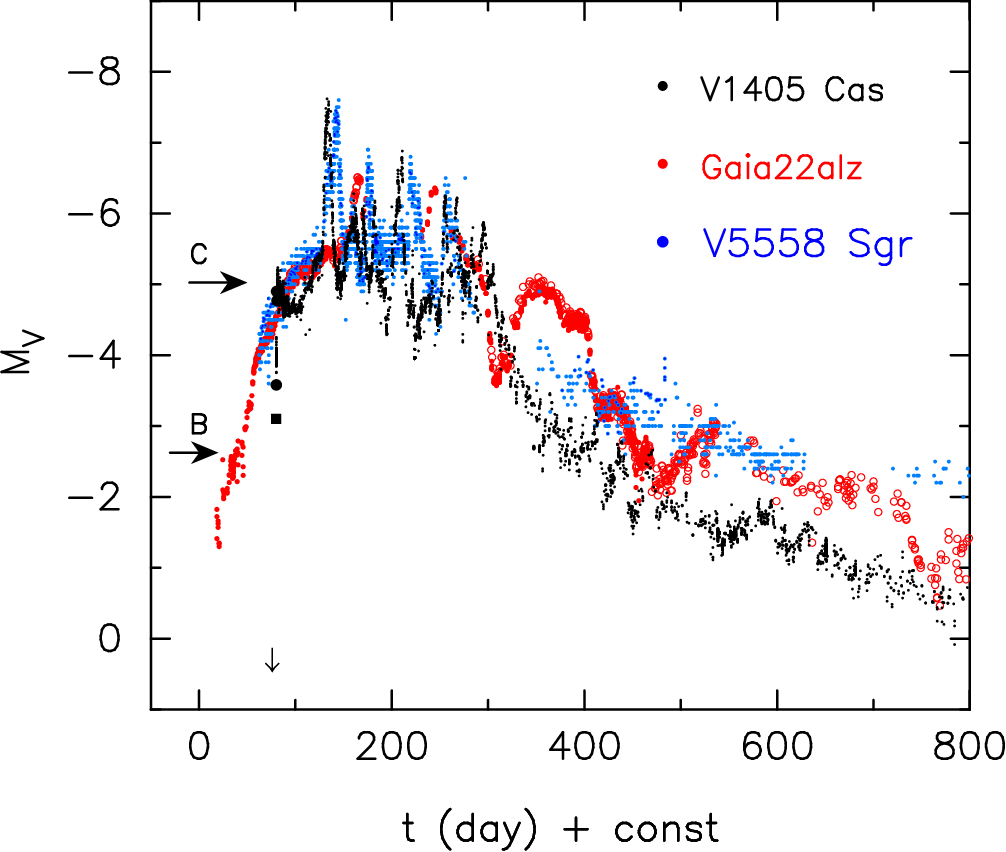}
\caption{
Comparison among V1405 Cas, Gaia22alz, and V5558 Sgr.  
The data of Gaia22alz and V5558 Sgr are the same as 
those in \citet{kat26gaia22alz}.  Horizontal shift is arbitrarily. 
The sources of the V1405 Cas data are shown in the caption of 
Figure \ref{light.Ne}. 
The rightward arrows indicate model epoch B corresponding to 
$\log T_{\rm ph}$ (K)=4.48 and model epoch C corresponding to 
$\log T_{\rm ph}$ (K)=4.0 for Gaia22alz \citep[see][for
details]{kat26gaia22alz}.   
}\label{overlapp}
\end{figure}

The distance modulus in the $V$ band is determined by a direct fitting
of our model $V$ light curves with the observation, $(m-M)_V=12.7$, 
in Figures \ref{overlapp} and \ref{light.Ne}. 
We adopt the distance of $d=1.7$ kpc from an arithmetic mean of
the Gaia DR3 distance estimates of star ID 2015451512907540480
($\varpi=(0\farcs 5776104\pm
0\farcs 025421817)\times 10^{-3}$, $m_{\rm G}=15.36$),
$d_{\rm geometric}=1.69\pm 0.07$ kpc and
$d_{\rm photogeometric}=1.71^{+0.14}_{-0.09}$ kpc 
\citep{bai21rf}.
Figure \ref{distance_reddening_v1405_cas} shows various 
distance-reddening relations toward V1405 Cas.
The black lines denotes the relation of Equation
\begin{equation}
(m-M)_{V, \rm nova} = 5 \log \left( {d \over {\rm 10~pc}} \right) 
+ 3.1 E(B-V).
\label{distance_modulus_extinction}
\end{equation}
 together with $(m-M)_{V,\rm nova}=12.7$.  
This black line 
crosses the Gaia distance of $d=1.7$ kpc (green line) at the
reddening of $E(B-V)=0.5$ (red line).

\citet{ayd26} obtained  the distance to V1405 Cas to be $d=2.05 \pm 1.5$ kpc, 
but adopted the Gaia distance without showing the reason. 
For the reddening, \citet{val23} obtained $E(B-V) =0.50 \pm 0.01$ 
as a mean of $E(B-V) =0.53$ from interstellar \ion{Na}{1} D1 line 
and $E(B-V) =0.49$ from diffuse interstellar band at 6614.5 \AA.  
\citet{ayd26} obtained $E(B-V) \simeq 0.60 \pm 0.2$ with absorption 
lines of diffuse interstellar bands.
Our crossing point at $d=1.7$ kpc and $E(B-V)=0.5$ in Figure 
\ref{distance_reddening_v1405_cas} is consistent with
\citet{val23}'s value of $E(B-V) =0.50 \pm 0.01$.
This set ($d=1.7$ kpc and $E(B-V)=0.5$) of distance-reddening
is consistent with 
\citet{chen19hu}'s Galactic 3D extinction map
(blue+cyan lines) in Figure \ref{distance_reddening_v1405_cas}.




\subsection{WD Mass}
\citet{hab26} estimated the WD mass in V1405 Cas to be $\sim 0.7~M_\sun$  
from the $t_3$-$M_{\rm WD}$ relation of \citet{liv92} in comparison of 
V1500 Cyg. Note that V1500 Cyg is a superbright nova \citep{hac26kv1674her3} 
and the use of $t_3$ time for the standard may overestimate the WD mass. 
Taking into account this effect, we should take \citet{hab26}'s $0.7~M_\sun$ 
as an upper limit of the WD mass.  On the other hand, 
we simply obtained the WD mass to be $\sim 0.6~M_\sun$ from the 
$t_3$-$M_{\rm WD}$ relation in Figure 2 of \citet{liv92}
against $\log t_3 = \log 175$ (day) =2.24.  

\subsection{Orbital Period}
The orbital period is obtained to be $P_{\rm orb}=0.1883907 \pm 0.0000048$
day from TESS pre-eruption light curve \citep{sch21}.
\citet{tag23} regarded that the progenitor system is a nova-like 
variable from the color and Gaia distance.
\citet{schaefer26} obtained the orbital period change of V1405 Cas
between before and after the outburst, that is,
$P_{\rm orb, pre}=0.1883896 \pm 0.0000018$ day and 
$P_{\rm orb, post}=0.1884043 \pm 0.000008$ day.
\citet{lun26} also obtained the orbital period of
$P_{\rm orb}=0.188395 \pm 0.000008$ day, 
and the WD spin period of $P_{\rm ~WD,spin}= 116.88$ s  
from the 2024 TESS post-eruption data.  


\begin{figure}
\epsscale{1.15}
\plotone{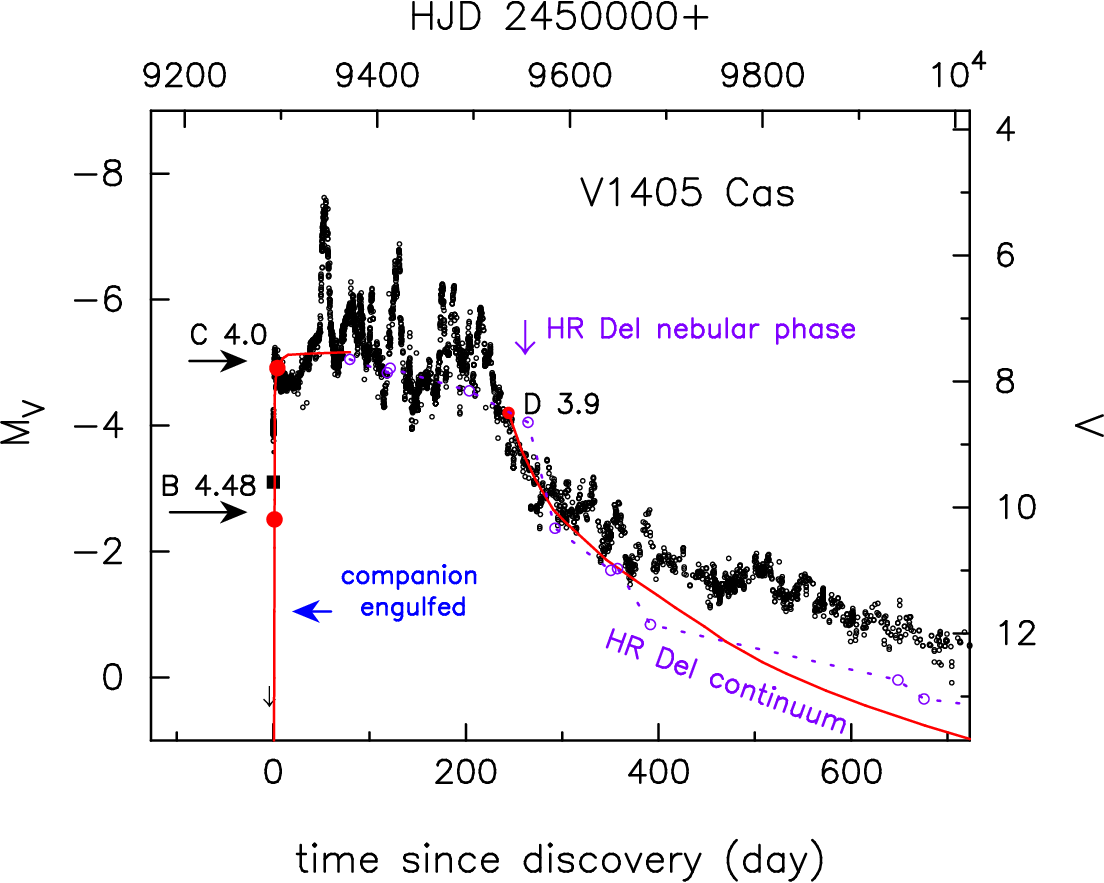}
\caption{
Comparison between the optical light curve of V1405 Cas and our 
model light curves.  We set the origin of time ($t=0$) at the
discovery time ($=$UT 2021 March 18.424 $=$JD 2459291.924,
large filled black square).
We determine the best fit value of $(m-M)_V=12.7$ by eye
when we increase $(m-M)_V$ from 12.0 to 13.5 by 0.1 mag step and 
in each step we fit our model light curve (red line) with the rising 
phase and the shoulder phase to the violent multi-peak phase
(see Figure \ref{overlapp}). 
The data of V1405 Cas are taken from the 
American Association of Variable Star Observers (AAVSO, black dots), 
CBET No.4945 \citep[small open black circles,][]{nai21},
and Y. Nakamura's discovery \citep[black square, ][]{nai21}. 
The red lines are the theoretical model of a $0.6~M_\sun$ WD
taken from \citet{kat26gaia22alz},   
on which three specific points are indicated; 
Point B ($\log T_{\rm ph}$(K)=4.48), Point C ($\log T_{\rm ph}$(K)=4.0), 
and Point D ($\log T_{\rm ph}$(K)=3.9).  
The leftside red line ends at $\log T_{\rm ph}$(K)=3.88.
The rightside red line starts at point D, which is the steady-state 
wind evolution model of our 0.6 $M_\sun$ WD.
The open purple circles connected by the dashed purple line indicate
the continuum-only $V$ band magnitude of HR Del \citep{dre77}.
The nebula phase begins at the downward arrow \citep{san74}. 
The leftward arrow indicates the epoch when the companion is engulfed by
the expanding WD envelope (see discussion in Section \ref{sec_period}
for more details).  
}\label{light.Ne}
\end{figure}

\begin{figure}
\plotone{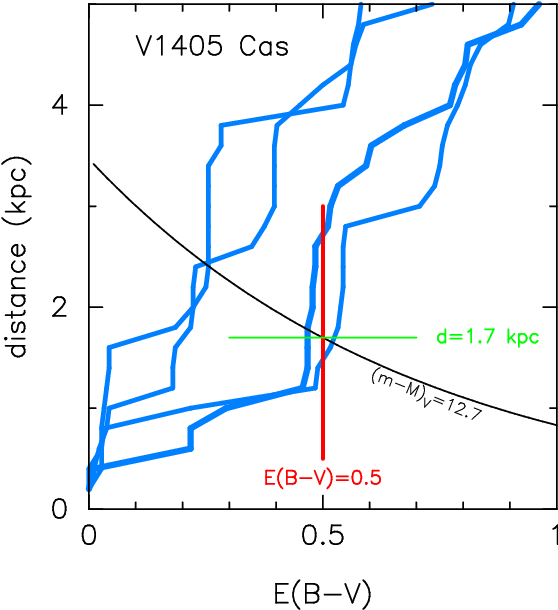}
\caption{
The distance-reddening relations toward V1405 Cas,
$(\ell, b)=(112\fdg6850, +0\fdg0513)$.
The horizontal green line denotes the Gaia DR3 distance estimate of
$d=1.7$ kpc \citep{bai21rf}.  The vertical red line corresponds to
the reddening $E(B-V)=0.5$ estimated by \citet{val23}.  
The black lines denotes the relation of Equation
(\ref{distance_modulus_extinction}) together with $(m-M)_{V,\rm nova}=12.7$
obtained in Section \ref{section_v1405cas}.
We add four distance-reddening relations
(thick cyan-blue lines) of \citet{chen19hu}, which correspond to four
nearby directions toward the nova, i.e.,
$(\ell, b)= (112\fdg65, +0\fdg05)$, $(112\fdg65, +0\fdg15)$,
$(112\fdg75, +0\fdg05)$, and $(112\fdg75, +0\fdg15)$.
This black line of $(m-M)_V=12.7$
crosses the Gaia distance of $d=1.7$ kpc (green line) at the
reddening of $E(B-V)=0.5$ (red line).
The crossing point is consistent with 
\citet{chen19hu}'s Galactic 3D extinction map.
\label{distance_reddening_v1405_cas}}
\end{figure}

\subsection{Similarity to Other Metamorphic Novae}

V1405 Cas shows strong similarity in the light curve to other metamorphic
novae.  Figure \ref{overlapp} shows the three novae V1405 Cas, Gaia22alz,
and V5558 Sgr.  We plot these light curve in the absolute $V$ magnitude
$M_V$, which is converted from the apparent $V$ magnitude $m_V$
with the distance modulus in the $V$ band of $(m-M)_{V, \rm nova}$
listed in Table \ref{table_novae}.
V1405 Cas satisfies the requirements (1), (3), and (4) 
in Section \ref{sec_introduction}. 

Now we summarize the similarity in spectral evolution between V1405 Cas 
and the other metamorphic novae. 

\citet{tag23} presented a series of very early spectra of V1405 Cas
from 9.88 hr to 81.90 hr after the discovery ($t_{\rm dis}=$JD 2459291.924). 
The first spectrum shows highly ionized species of \ion{He}{2} or \ion{N}{3},
which are quickly replaced by lower-ionization lines, such as \ion{N}{2},
\ion{Si}{2}, or \ion{O}{1}.
The later features are similar to V5558 Sgr \citep{tan11}. 
Also the spectra of V1405 Cas around days 32-53 after the discovery
show many weak \ion{Fe}{2} lines together with \ion{He}{1} lines
which are similar to the corresponding epoch C in Gaia22alz (day 106).
After the prominent optical peak (post-maximum, day 79), V1405 Cas shows  
the spectrum with \ion{Fe}{2} and \ion{He}{1} lines with P Cygni 
profile, which are similar to that of the post-maximum phase of Gaia22alz
(on day 203).   In the color evolution, V1405 Cas shows almost constant
intrinsic color of $(B-V)_0 \approx 0.1$ during the first 100 days.
The intrinsic $(B-V)_0$ color is defined/calculated by
\begin{equation}
(B-V)_0\equiv (B-V) - E(B-V),
\label{intrinsic_color_definition}
\end{equation}  
where $(B-V)$ is the apparent $B-V$ color and $E(B-V)$ is the reddening.
This trend of $(B-V)_0 \approx 0.1$ is common among the color evolutions
of the other metamorphic novae V723 Cas, HR Del, and V5558 Sgr
\citep[Figure 22 of ][see Section \ref{sec_color} for details]{hac14k}.
In this way, V1405 Cas shows similar spectral evolution to the other 
metamorphic novae. 
Therefore, V1405 Cas satisfies all the conditions of metamorphic novae 
(1)-(4) listed in Section \ref{sec_introduction}. 





\subsection{Light Curve Fitting}
Figure \ref{light.Ne} shows optical light curve of V1405 Cas in addition
to the theoretical model light curves presented in \citet{kat26gaia22alz}.
As V1405 Cas is suggested to be a neon nova by \citet{tag23} and 
\citet{hab26}, we assume a neon-rich chemical composition of the envelope,
i.e., Ne nova 2 (Ne2) in Table 2 of \citet{hac06kb}, i.e.,
$X=0.55$, $Y=0.3$, $X_{\rm CNO}=0.1$, $X_{\rm Ne}=0.03$, and $Z=0.02$,
where $X_{\rm CNO}$ and $X_{\rm Ne}$ are the extra CNO elements and extra Ne,
respectively. 
The leftside red line depicts the static envelope evolution model with 
no wind mass loss for a $0.6~M_\sun$ WD with the envelope mass of 
$2.5 \times 10^{-4}~M_\sun$ \citep[Model M06.Ne.25 in ][]{kat26gaia22alz}. 
The rightside solid red line depicts the light curve of wind mass loss 
evolution models of $0.6~M_\sun$ WDs \citep{hac06kb} that started from 
point D.

This figure also shows the open purple circles connected by the dashed
purple line.  This indicates the continuum-only $V$ band magnitudes
of HR Del obtained by \citet{dre77}.  The continuum-only $V$ light curve
decays much faster than the $V$ light curve of HR Del after 
the nebula phase begins at the downward arrow \citep{san74}.
The difference between these two $V$ light curves are owing to
the contribution of the nebular lines such as [\ion{O}{3}]. 

In V1405 Cas, the [\ion{O}{3}] lines do not dominate, but the
H$\alpha$ line is the most prominent line after day 200 \citep{val23, hab26}. 
If emission lines contribute much to the $V$ magnitude 
\citep[as in V339 Del; Figure 9 of ][]{hac24v339del}, the continuum-only $V$
light curve of V1405 Cas would be fainter than the observed $V$ light curve. 
In this sense, the decay phase of V1405 Cas can be roughly 
explained by our model $V$ light curve because our model $V$ light curve
includes only continuum emission \citep[free-free emission, ][]{hac06kb}.  

In the present paper, we concentrate on the analysis of mass loss 
mechanism during the large amplitude variation phase, until day 200. 
The light curve fitting itself is not the aim of the present work,
so we do not go into detail of our model $V$ light curves any more.

\begin{figure*}
\epsscale{1.05}
\plotone{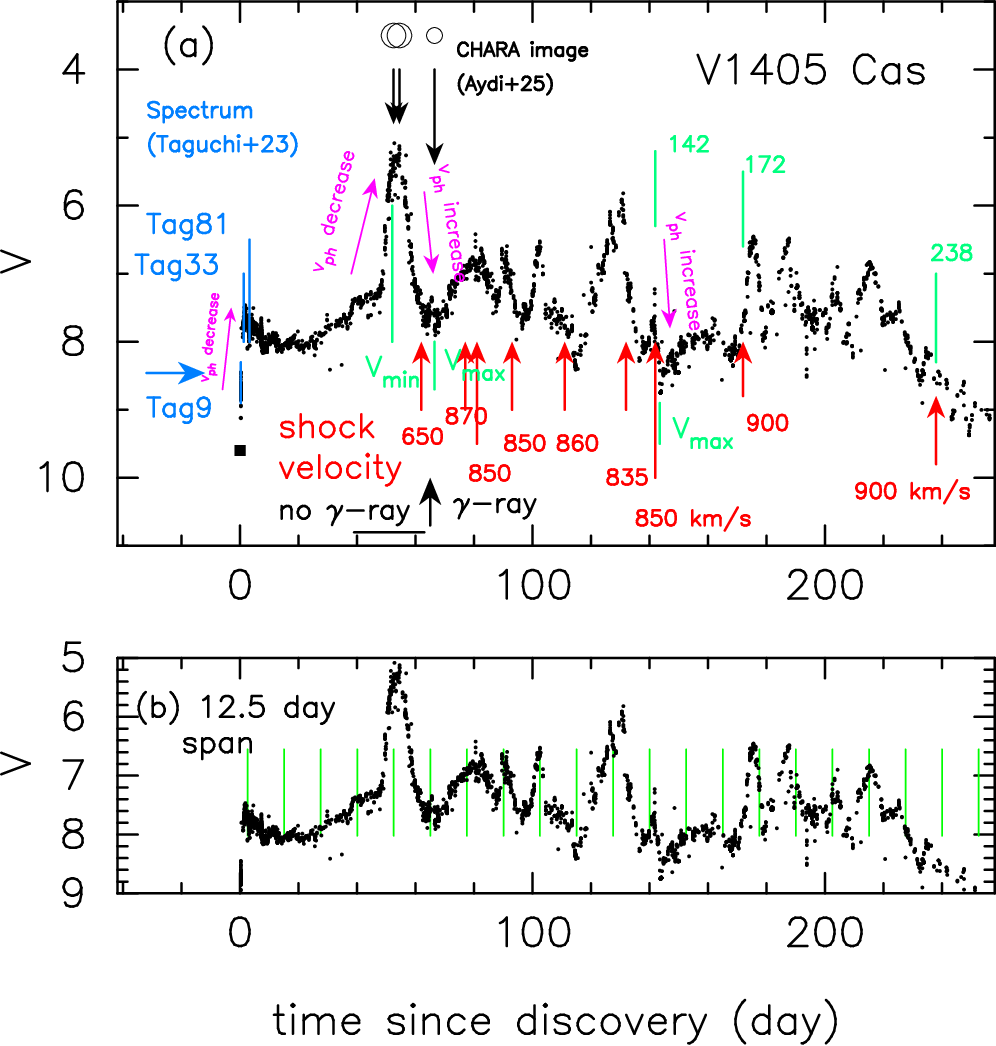}
\caption{
(a) Close up view of the $V$ light curve in the early phase of V1405 Cas. 
The data are taken from CBAT No.4945 \citep{nai21} and AAVSO.  
The large filled black square is for the discovery by Y. Nakamura 
\citep{nai21}.
The three vertical blue lines show the three among six epochs 
of the spectra taken by \citet{tag23}, i.e., Tag9 at $t=$9.88, 
Tag33 at 33.94, and Tag81 at 81.90 hr after the discovery. 
The epoch of the first gamma-ray detection is indicated by the upward 
black arrow \citep{bus21}. No gamma-rays are detected in the preceding
24 days. The downward vertical black arrows indicate the epoch of the Center
for High Angular Resolution Astronomy Array (CHARA) near-IR images
\citep{ayd26}.
The vertical green-cyan lines labeled $V_{\rm max}$ or $V_{\rm min}$ 
indicate the epoch that P Cygni trough 
shows the maximum or minimum value. 
The vertical lines in the upper side of the light curve 
show the date corresponding to the spectral analysis in the main text. 
The upward red arrows indicate the shock velocity at 
the epoch of spectrum in Section \ref{section_shock}. 
(b) Same as that of panel (a), but the green vertical lines indicate 
every 12.5 day period of $\tau_{\rm dyn}$ (See Section \ref{sec_timescale}).
}\label{v1405cas.comment}
\end{figure*}

\section{Observational Clues for Mass Loss Mechanism}
\label{section_obs}


In this section we examine observational properties of V1405 Cas 
reported in the literature from the view point of metamorphic transition. 
We have found important clues that suggest a mechanism of mass outflow.  
The main indicators associated to the mass loss mechanism are summarized 
in Figure \ref{v1405cas.comment}. In the following, 
we explain these clues one by one.

\subsection{Constant $(B-V)_0$ and free-free emission}
         \label{sec_color}

The color evolution is an important clue for mass loss mechanism. 
\citet{ayd26} presented the evolution of intrinsic colors $(B-V)_0$, 
$(V-R)_0$, and $(R-I)_0$ during the first 100 days 
(see their Supplementary Figure 16) taken from the 
American Association of Variable Star Observers (AAVSO).  
The color $(B-V)_0$ is quite constant around $(B-V)_0=0.03$  
including the first and second peak. 
They used $E(B-V)\simeq 0.60 \pm 0.20$. 
With our adopted extinction $E(B-V)=0.5$ and Equation
(\ref{intrinsic_color_definition}), the intrinsic color 
is about $(B-V)_0=0.13$. 

The constant color is the characteristic property of 
free-free emission, of which the flux is $F_\nu \propto \nu^0$,
where $\nu$ is the frequency.   
If the optically thin free-free emission dominates the optical flux,
the color becomes $(B-V)_0=0.13$ independently of the temperature of the
emitting region \citep{hac14k, hac19ka, hac19kb}. 
In the blackbody emission at the photosphere, the color changes
with time as the temperature at the photosphere $T_{\rm ph}$ changes  
\citep[e.g. V1500 Cyg][]{gal76}.
Therefore, a constant $(B-V)_0$ color evolution suggests free-free
emission, rather than blackbody emission. 

We therefore conclude that wind mass loss lasts during the first 100 days
and the optical spectrum of V1405 Cas is dominated by free-free 
emission from the very early phase of the outburst until, at least, 
100 days, including the several optical peaks. 

\citet{hac14k} already argued that the metamorphic novae V723 Cas, HR Del,
V5558 Sgr show constant $(B-V)_0 \sim 0.15$ throughout their multiple peak
phases (see their Figure 20) and their optical spectra are dominated
by optically thin free-free emission. 
This property of $(B-V)_0=0.13$ has been discussed in some classical novae, 
e.g., FH Ser \citep[Figure 3(a) of ][]{hac21k} and V2362 Cyg \citep[Figure
15(d) of][]{hac21k}.


\subsection{When does the mass loss start?:
Early evolution of H$\alpha$ profile until day 41}
\label{sec_MLstart}

In a metamorphic nova, the nova evolution starts with a hydrostatic
expansion of the envelope (no mass loss) and then transforms to a wind
mass loss evolution.  The emergence of a P Cygni profile indicates
the start of mass ejection.
In Gaia22alz, the spectra show no P Cygni profile at epoch B but 
do at epoch C in Figure \ref{overlapp},
thus, the mass loss started between epoch B and epoch C,
i.e.,between $M_V = -2.63$ and $M_V = -5.0$ \citep{kat26gaia22alz}.

\citet{tag23} obtained successive spectra of V1405 Cas in the very early
rising phase taken with the Seimei telescope \citep{kur20}.  Their spectra,
from $t=8.99$ hr to $t=81.9$ hr, all shows P Cygni absorption profiles
in H$\beta$ and \ion{He}{1} 7065\AA\  lines.
Here, we define the origin of time ($t=0$) as the discovery time.
Thus, the wind mass loss began at such a very early time. 
The earliest epoch of their spectroscopy is at $V=8.5$,  
which corresponds to $M_V=-4.2$ 
with $(m-M)_V=12.7$.  
Therefore we suppose that the mass loss started in V1405 Cas at 
a similar epoch to Gaia22alz.  


Figure \ref{spectrum.early} shows the H$\alpha$ profile on days 2-41 
taken from Supplementary Figure 20 of \citet{ayd26} in the machine readable 
form. 
The first small optical peak decays to a local minimum on day 2 and the
blue-shifted absorption trough almost disappears on days 3-4
(Figure \ref{spectrum.early}(a)).  It appears
again on day 5 but disappear on day 6 (Figure \ref{spectrum.early}(b)).  

These unstable appearance of absorption dip may reflect unstable 
launch of wind mass loss.  In the metamorphic transition,
the nova envelope starts a static evolution,
but the envelope structure changes to that of 
the optically thick wind evolution. 
This wind may begin first from a restricted area on the envelope. 
Thus, the winds emerge from some areas on the envelope. 
In a relatively early phase of engulfment of the companion,
these areas could change from time to time along with the companion motion
in the envelope.  As a result, the absorption trough could
occasionally change deeper or shallower.

\subsection{Anti-correlation between the brightness and velocity}
\label{sec_MvsV}

\citet{tag23} reported that the velocities of  
P Cygni absorption troughs of H$\beta$ and \ion{He}{2} 
decrease with time toward the optical maximum (see their Figure 4). 
Its velocity of H$\beta$ line decreases from $-1600$ km s$^{-1}$
at $t=9.88$ hr to $-1300$ km s$^{-1}$ at $t=$81.90 hr. 
They also show such velocity decreases 
in the H$\alpha$ and \ion{He}{1} 4471\AA\  lines. 
In short, the velocity is systematically decreasing as the $V$ becomes 
brighter toward the small optical peak on day 2.

\begin{figure}
\epsscale{1.15}
\plotone{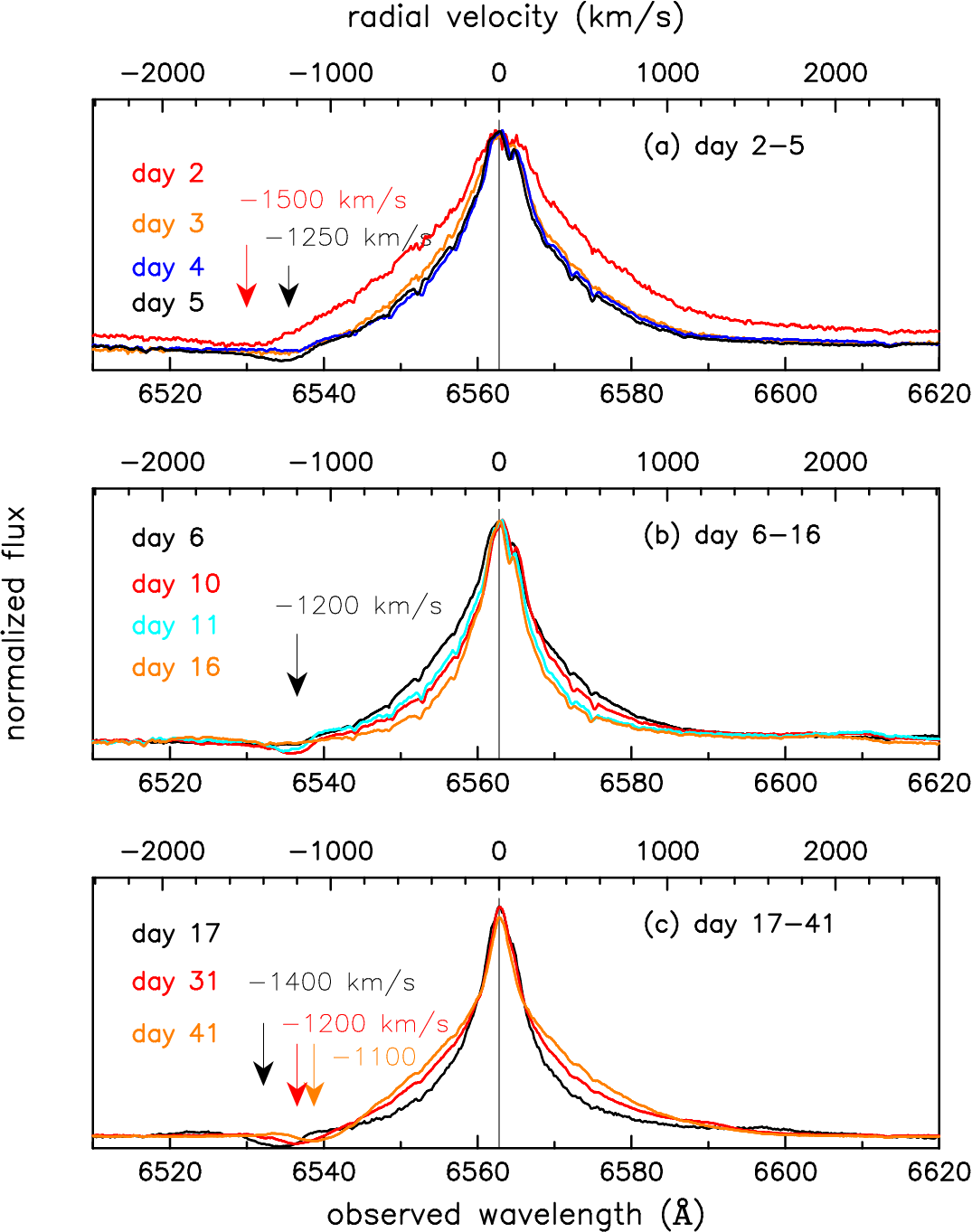}
\caption{Normalized H$\alpha$ profiles for V1405 Cas.  
Data are taken from the online website 
cited in \citet{ayd26}.
(a) Profiles on day 2, 3, 4, and 5.
The downward arrows indicate the absorption troughs at $-1500$ and $-1250$ 
km s$^{-1}$ on day 2 and 5, respectively. 
(b) On day 6, 10, 11 and 16. The $-1200$ km s$^{-1}$ trough on day 6.  
(c) On day 17, 31, and 41. Each arrow corresponds to each date of
the same color.  
}\label{spectrum.early}
\end{figure}

\begin{figure}
\epsscale{1.15}
\plotone{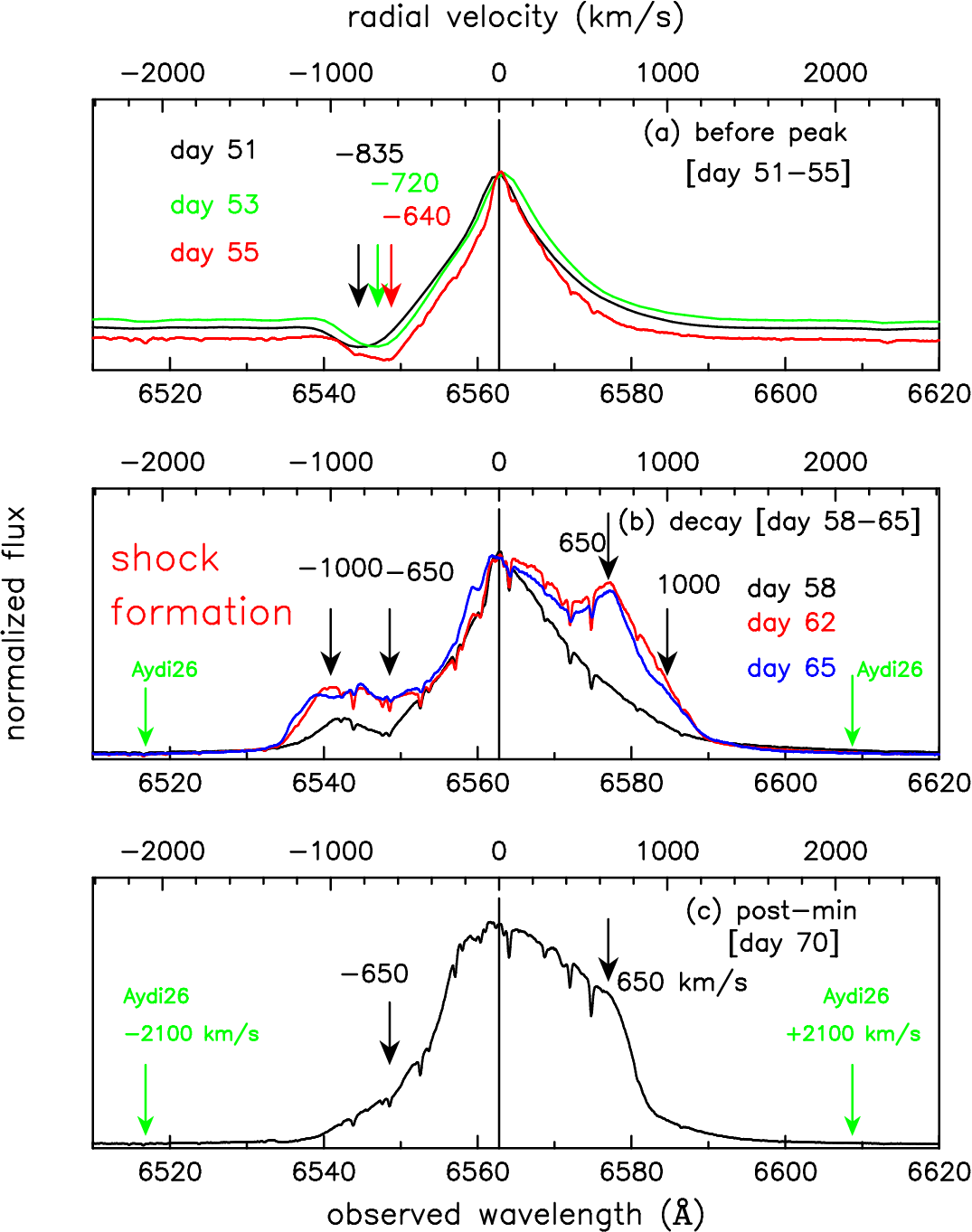}
\caption{
Same as those in Figure \ref{spectrum.early}, but from day 51 to day 70.
(a) On day 51, 53, and 55.
The H$\alpha$ profile before/around the prominent peak on day 54.
(b) On day 58, 62, and 65. 
(c) On day 70. 
A pair of green arrows show $\pm 2100$ km s$^{-1}$, the edge of the emission 
line of FWZI of $4200$ km s$^{-1}$ noted by \citet{ayd26}.
See Section \ref{section_Aydi}.
}\label{spectrum}
\end{figure}

\begin{figure}
\epsscale{1.15}
\plotone{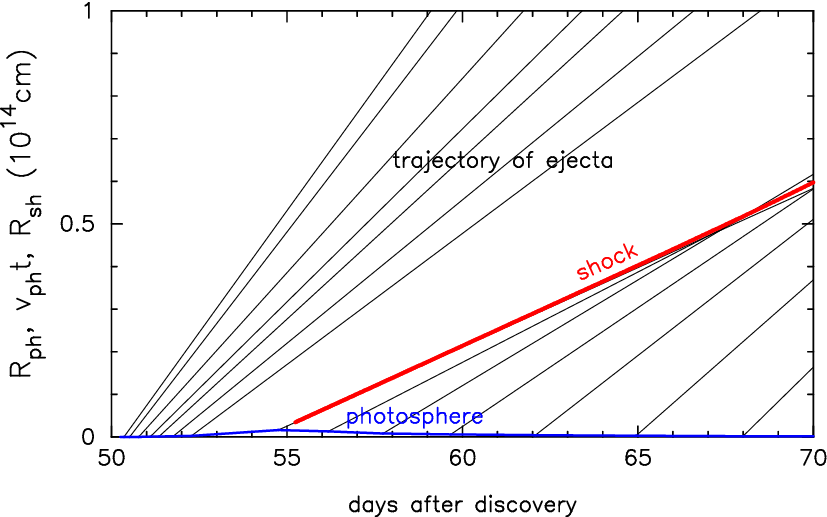}
\caption{
Trajectories (thin black lines) of the winds ejected
from a nova, mimicking around/near the first optical peak of V1405 Cas.
We also add the position of the strong shock (thick red line) and
the position of the photosphere (thick blue line).
}\label{trajectory_v1405cas}
\end{figure}

Also the spectra obtained by \citet{ayd26} show monotonic decrease 
of the radial velocity. Figure \ref{spectrum.early} shows 
the radial velocity decrease from $\sim -1500$ km s$^{-1}$ to 
$\sim -1100$ km s$^{-1}$ during days 2-41.  
Also Figure \ref{spectrum}(a) shows the velocity decrease 
from 835 km s$^{-1}$ to 640 km s$^{-1}$ between day 51 and 55, 
although it would be partly obscured by a newly appeared emission component. 
To summarize, there is an anti-correlation of the velocity and
optical brightness during the period between the small peak (day 2)
and the brightest peak (day 54).
Here, we assume that the nova ejecta is spherically symmetric 
and the velocity means the radial velocity of the ejecta, as illustrated
in Figures \ref{trajectory_v1405cas} and \ref{shock}.




A similar anti-correlation is reported in other metamorphic novae. 
For V5558 Sgr, \citet{tan11} said ``the radial velocity 
becomes low at the brightness maximum, and becomes high outside 
the brightness maximum.'' 
In Gaia22alz, the velocity of H$\beta$ P Cygni absorption profile
decreases monotonically from day 68 to the brightest optical maximum
on day 178 in the spectra presented by \citet{ayd23}.
After the solar conjunction gap of their data,
the velocity again decreases toward the next maximum (day 257)
(see their Figure 3).  Thus, the anti-correlation between the 
optical brightness and ejecta velocity is a common property 
among the metamorphic novae. 
It should be also noted that this anti-correlation between the 
optical brightness and ejecta velocity is observed in the early phase
of classical novae \citep[e.g.,][]{ayd20ci}.

Figure \ref{v1405cas.comment} indicates the notable epochs of 
minimum and maximum brightness and the trend of radial velocity
increase/decrease
(vertical green-cyan lines labeled $V_{\rm min}$ or $V_{\rm max}$). 
This anti-correlation between the optical brightness and ejecta velocity
is a strong observational clue for the wind acceleration mechanism. 
In classical novae,
the photospheric velocity $v_{\rm ph}$ of an optically thick wind
decreases with time toward optical maximum while it increases with time
after optical maximum \citep{kat22sha}.  Note that we express nova winds
as ``optically thick winds'' because winds are accelerated deep inside
the photosphere (optically thick region).  When it
emerges from the nova (WD) photosphere, $v_{\rm ph}$ already reaches 
the terminal velocity \citep{fri66,kat94h}. 
The winds become optically thin outside the photosphere. 





\subsection{Correlation between the brightness and angular size}
\label{sec_size}

\citet{ayd26} presented three IR images of V1405 Cas, 
two are taken at the optical peak (day 53 and day 55) and 
the other is on the optical minimum (day 67). These dates are 
indicated in Figure \ref{v1405cas.comment}.  
The angular size of the ``emitting photosphere'' of V1405 Cas
decreases to about a half between the optical peak and minimum
while the optical flux decreases by $\Delta V\sim 3$ mag.   
Although we have information only of two different epochs,
there is a positive correlation of the brightness and the photospheric radius.

A positive correlation between the optical brightness and 
the photospheric radius has been reported in the classical nova V1674 Her 
\citep[e.g., Figure 8 in ][]{kat25v1674her}.  
Thus, we can see common properties between V1405 Cas and a classical nova.  
These simply mean that the mass ejection mechanism is the same as 
that of classical novae, i.e., optically thick winds.  We do not
need to introduce other special mechanisms for mass ejection in V1405 Cas.




\section{Shock and absorption/emission line systems}
\label{section_shock}

\subsection{Gamma-ray emission and shock}
\label{sec_gammaray}

GeV gamma rays ($100$ MeV $< E_\gamma < 300$ GeV) were detected
in V1405 Cas with the Large Area Telescope (LAT) on board Fermi Gamma-ray
Space Telescope (Fermi/LAT).  

This gamma-ray flux is very weak, as small as
$\sim 0.9 \times 10^{-7}$ photons cm$^{-2}$ s$^{-1}$ \citep{ayd26},
compared with the classical nova V1674 Her  
in which $(1.6 \pm 0.5)\times 10^{-6}$ photons cm$^{-2}$ s$^{-1}$
is observed \citep{sok23}. 
Considering the difference in the distance to V1674 Her \citep[$d$=8.9 kpc,
][]{kat25v1674her}
and V1405 Cas ($d=1.7$ kpc), the gamma-ray photon flux ratio is 
$(0.9 \times 10^{-7}/1.6 \times 10^{-6}) \times 
(1.73$ kpc$/8.9$ kpc$)^2 \sim 2\times 10^{-3}$. 
This weak gamma-ray flux may be a result of lower shock temperature.
The temperature of the shocked matter depends on the velocity difference 
between the ejecta and shock. 

We estimate, below in Section \ref{sec_shock}, 
the shock velocity to be $v_{\rm shock}\sim 650$ km s$^{-1}$
and wind (ejecta) velocity to be $v_{\rm wind}\sim 1000$ km s$^{-1}$, 
and then the difference to be $v_{\rm wind} - v_{\rm shock} \sim 350$
km s$^{-1}$ for V1405 Cas.  In V1674 Her, these velocities are 
$v_{\rm shock}\sim 3000$ km s$^{-1}$
$v_{\rm wind}\sim 5000$ km s$^{-1}$, 
$v_{\rm wind} - v_{\rm shock} \sim 2000$ km s$^{-1}$ \citep{kat25v1674her}.
The shocked thermal temperature is estimated by
\begin{equation}
kT_{\rm sh} = {3 \over 16} \mu m_p
\left( v_{\rm wind} - v_{\rm shock} \right)^2,
\label{shock_kev_energy}
\end{equation}
and the thermal energy generation rate at the shock is given by
\begin{equation}
L_{\rm sh} = {{9}\over {32}} {\dot M}_{\rm wind}
{{( v_{\rm wind} - v_{\rm shock} )^3} \over {v_{\rm wind}}},
\label{shocked_energy_generation}
\end{equation}
where $k$ is the Boltzmann constant, $T_{\rm sh}$ is the temperature
at the shock, $\mu$ is the mean molecular weight ($\mu =0.5$ for hydrogen
plasma), and $m_p$ is the proton mass, $L_{\rm sh}$ is the thermal energy 
generation rate, and $\dot{M}_{\rm wind}$ is the wind mass loss rate
\citep[see, e.g.,][]{met14hv}.
Then, the shock temperature calculated to be
$k T_{\rm sh}\sim {\rm 1 ~keV~} ((v_{\rm wind} - v_{\rm shock})/1000{\rm
~km~s}^{-1})^2 = 0.12$ keV and 4 keV, respectively.
Assuming that $\dot{M}_{\rm wind}=1.2\times 10^{-4} ~M_\sun$ yr$^{-1}$
\citep{kat25v1674her} and $1\times  10^{-5} ~M_\sun$ yr$^{-1}$, we obtain
$L_{\rm sh}\sim 8\times 10^{34}$ erg s$^{-1}$ and
$\sim 3.5\times 10^{37}$ erg s$^{-1}$, respectively.
The ratio of $L_{\rm sh}$ between V1405 Cas and V1674 Her
is about $2.3\times 10^{-3}$.
Thus, the velocity difference makes the very small gamma-ray flux ratio.

The gamma-ray emission indicates the presence of a shock. 
Figure \ref{v1405cas.comment} shows the epoch of the gamma-ray 
detection as well as non-detection period \citep{bus21,ayd26}. 
The hard X-rays are also detected between day 70 and day 90 
\citep[see Supplementary Figure 15 in ][]{ayd26}. 

It is important that gamma rays were not detected before the 
optical maximum but detected several days after that. 
This delay of high-energy emission from the optical peak is 
consistent with the shock formation theory of classical novae 
\citep{hac22shock} based on the optically thick wind mass loss.

\citet{hac22shock} theoretically  
explained the delayed gamma-ray emission in nova outbursts;
before optical maximum,
later ejected matter has a smaller velocity than that of earlier ejecta
and therefore the ejecta expands. On the other hand, 
after the optical maximum, later
ejected matter has a larger velocity than that of earlier ejecta so that
it catches up with the former ejected matter and makes a strong shock
(Figure \ref{trajectory_v1405cas}).
This nova evolution calculation demonstrates that a shock naturally 
arises in a spherically symmetric winds. 
The presence of a shock does not necessarily mean multi-dimensions 
outflows as proposed for V1674 Her by \citet{ayd26}.    
The shock formation theory \citep{hac22shock}
has been applied to several classical novae,
in which gamma-rays are detected after the optical peak, e.g., 
V339 Del \citep{hac24v339del}, and V1674 Her 
\citep[see Figure 1 in ][]{hac26kv1674her3}. 
The delayed gamma-ray detection after the optical peak in V1405 Cas  
suggests that the mass loss mechanism in V1405 Cas could be 
common among the classical novae, i.e., optically thick winds.

\subsection{Temporal increase in $(V-R)_0$: indication of shock formation}
\label{sec_colorVR}  

Whereas $(B-V)_0$ is quite constant, the $(V-R)_0$ color
temporarily increases from $\sim 0.2$ to $ \sim 0.7$
in a short period between day 57 and day 67.   
\citet{ayd26} assigned this increase to the contribution from 
the strong H$\alpha$ emission in the $R$ band. 

Such a color change is known in classical novae. 
When a strong shock arises, the optically-thin hot shocked plasma
contributes to the flux increase of H$\alpha$ line.
For example, in the classical nova V339 Del, 
the H$\alpha$ emissions from the shocked shell increases 
by three magnitudes, i.e., $\Delta m_{{\rm H}\alpha} \sim -3$ mag,
while the optically-thin shocked plasma does not contribute
to the $V$ band magnitude \citep[see Figure 9 in][for V339 Del]{hac24v339del}. 

The $(V-R)_0$ color in V1405 Cas changed several days after 
the optical maximum.  This is consistent with 
the gamma-ray and hard X-ray detection several days after the 
bright optical peak on day 54. 
Also a delay is consistent with the shock formation theory that 
the shock arises after the optical maximum because the ejecta velocity
increases after the optical peak \citep{hac22shock}. 



\subsection{Shock formation after the optical peak}
\label{sec_51.70}

The radial (expansion) velocity continuously decreases 
until day 55 (optical maximum) as shown in Figure \ref{spectrum}(a), 
and new faster components appear in Figure \ref{spectrum}(b). 

These spectral features can be explained with the shock formation theory 
in classical novae \citep{hac22shock, hac26kv1674her3, kat25v1674her}
based on a fully self-consistent nova outburst model calculated
by \citet{kat22sha}. These authors showed in their light curve 
calculation that the velocity at the photosphere decreases toward 
optical maximum but turns to increase after that. 

Figure \ref{trajectory_v1405cas} shows the trajectory of ejecta shell 
at radius $r(t)$ having a constant velocity $v_{\rm ph}(t_{\rm ej})$,
that is, $r(t)= R_{\rm ph}(t_{\rm ej}) + (t-t_{\rm ej})\times v_{\rm ph}
(t_{\rm ej})$, where $t$ is the time, $R_{\rm ph}(t_{\rm ej})$  is
the photospheric radius at the ejection time of $t_{\rm ej}$, and
$v_{\rm ph}(t_{\rm ej})$ is the photospheric velocity at $t_{\rm ej}$. 
We assign the wind velocity as the radial velocity in Figure \ref{spectrum}.
Before the optical peak the radial velocity decreases with time so  
each trajectory of a shell 
departs from each other in the $t$-$r$ plane
as shown in Figure \ref{trajectory_v1405cas}. 
As a result, no shock arises before the optical peak.

After the optical peak, the wind velocity at the photosphere 
increases with time.  The later ejected matter has a larger velocity 
to collide with the former ejected matter to make a strong shock. 
Figure \ref{trajectory_v1405cas} shows that 
each trajectory converges in the $t$-$r$ plane. 
A shock is formed after the optical maximum and moves outward. 
Figure \ref{shock} depicts the location of such a shock (shocked shell)
in the nova ejecta.

The $V$ magnitude drops by three magnitudes between the peak 
(on day $\sim 54$) and optical minimum (on day $\sim 66$) 
as shown in Figure \ref{v1405cas.comment}.  Figure \ref{spectrum}(b)
shows the spectra during this decay phase. 
This period corresponds to the epoch that the $(V-R)_0$ color 
increases owing to a shock formation (see Section \ref{sec_colorVR}). 
Also gamma-ray detection several days after the optical peak is  
consistent with the appearance of $\pm 1000$ km s$^{-1}$ component 
a week after the optical peak.


\subsection{Shock properties in the spectra: day 51-70}

Two pairs of new components appeared in the H$\alpha$ line profile as in 
Figure \ref{spectrum}(b).
One is a pair of $\pm 1000$ km s$^{-1}$ emission lines 
which develop from day 58 to day 65, but almost disappeared on day 70,  
i.e., this component appears only in the optical decay phase.  
We regard this $\pm 1000$ km s$^{-1}$ component as 
the velocity of winds ejected during days 58-65.

This emission lines of $\pm 1000$ km s$^{-1}$ become weak 
and almost disappeared on days 60-70. 
This disappearance 
can be understood as the rapid decrease in the mass loss rate.  
As shown later in Section \ref{sec_corr_vel},
the free-free emission mainly depends on the wind mass loss rate  
(Equation (\ref{free-free_flux_v-band})), and 
the $V$ luminosity decreases with the wind mass loss rate 
\citep[e.g. ][]{kat22sha}.

\begin{figure}
\epsscale{1.25}
\plotone{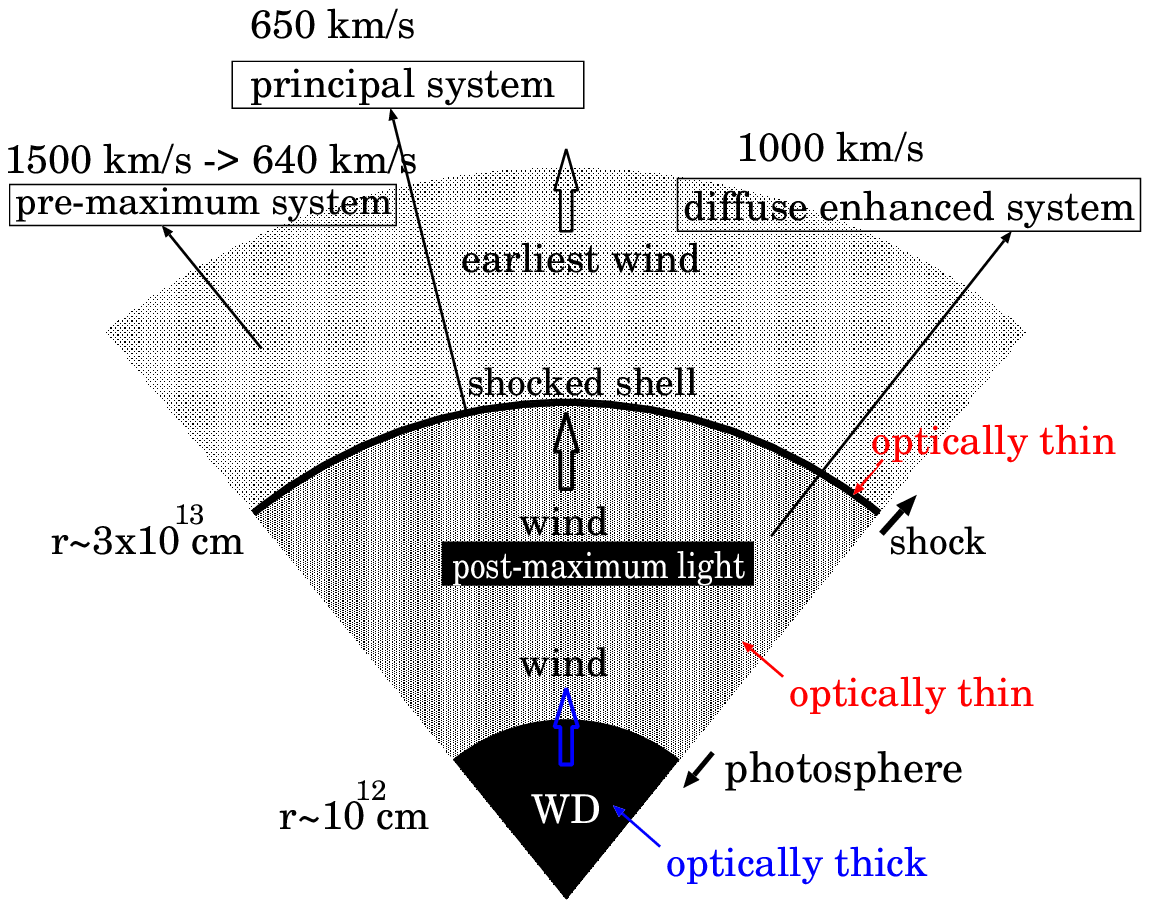}
\caption{
Configuration of the ejecta around days 62-65 (post maximum) 
of V1405 Cas, i.e., the decay phase toward optical minimum. 
The nova ejecta is divided into three parts, a shocked shell, 
inner wind, and outer earliest wind. 
The shocked shell is geometrically thin and moves outward with 
$v_{\rm shock}\sim 650$ km s$^{-1}$, which corresponds to
the principal absorption/emission line system defined by \citet{mcl42}.
The earliest wind has the velocity of 1500 $\rightarrow$ 640 km s$^{-1}$,
which corresponds to the pre-maximum absorption/emission line system.
The later wind after the optical peak 
has the velocity of $v_{\rm ph} \sim 1000$ km s$^{-1}$ and represents
the diffuse enhanced absorption/emission line systems.   
The later ejected winds ($\sim 1000$ km s$^{-1}$) collide with
the earliest wind and make a strong shock.
This figure is taken from Figure 4 of \citet{hac22shock}, and slightly
modified. 
}\label{shock}
\end{figure}

\begin{figure}
\epsscale{1.15}
\plotone{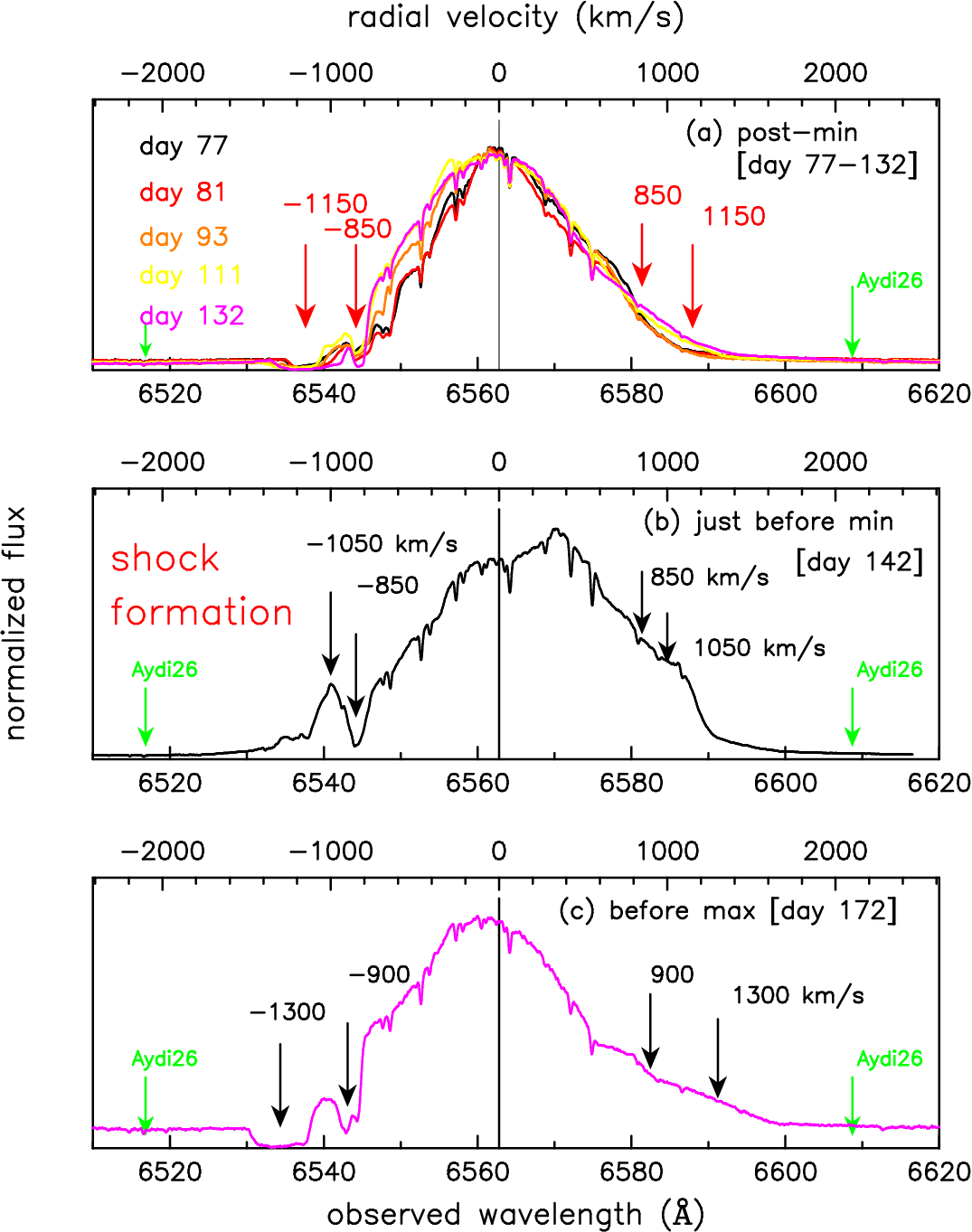}
\caption{Same as those to Figure \ref{spectrum.early} but for day 77 -172. 
The downward red arrows in panel (a) indicate the radial velocity at day 81. 
The green arrows show $\pm 2100$ km s$^{-1}$, the edges of the emission
line with FWZI 4200 km s$^{-1}$ noted by \citet{ayd26}.
}\label{spectrum.100}
\end{figure}

The other new feature is a pair of blue-shifted/red-shifted $\pm 650$ km
s$^{-1}$ components.  This component remains until day 70, 77, and 81 
(Figure \ref{spectrum.100}) after the 
$\pm 1000$ km s$^{-1}$ emission lines disappeared on day 70.  
The $\pm 650$ km s$^{-1}$ components appears as absorption 
in the blue-shifted side, but emission in the red-shifted side.
Therefore, this shell component should be located outside the $\pm 1000$
km s$^{-1}$ emission line source.
We regard that the $\pm 650$ km s$^{-1}$ component represents 
the shocked shell velocity, and $\pm 1000$ km s$^{-1}$ is the velocity 
of the inner wind in the post-maximum phase (Figure \ref{shock}).



The properties of V1405 Cas in this period are common to classical novae.
The $V$ light curve decays smoothly by three magnitudes, keeping the 
intrinsic color of free-free emission (see Section \ref{sec_color}).  
The velocity increases, and the IR source shrinks
(see Section \ref{sec_size}).
All of these are the properties of the optically thick winds
\citep{kat22sha, kat25v1674her}.
Our theoretical light curve calculations of classical novae show that 
the wind mass loss rate decreases as the $V$ magnitude becomes fainter  
\citep[e.g., ][]{kat22sha}.

\subsection{Shock and McLaughlin's absorption/emission line systems}
\label{sec_shock}

\citet{mcl42} summarized absorption/emission lines of classical novae
and proposed several classifications.  The author introduced three line systems
for relatively early phase of nova outbursts: (i) the pre-maximum,
(ii) principal, and (iii) diffuse enhanced absorption/emission line systems.
This classification is closely related to the shock formation in novae.

Figure \ref{shock} illustrates a nova ejecta post-maximum configuration, 
which is taken from Figure 4 of \citet{hac22shock}, but slightly modified 
to match the V1405 Cas outburst around days 62-65.
A shock has already propagated far outside the nova (WD) photosphere 
(see Figure \ref{trajectory_v1405cas}).  

The ejecta is divided by the shocked shell into three parts,
each of which moves with a different radial velocity.
Each absorption/emission line system originates from each part, 
therefore, has a different radial velocity.  
\citet{hac22shock} assigned D. B. McLaughlin's
line systems to (i) the earliest wind, (ii) shocked shell, and (iii) inner
wind, respectively, as illustrated in Figure \ref{shock},
based on a fully self-consistent nova outburst model calculated
by \citet{kat22sha}.
In this way, the three different velocities are explained with 
one-dimensional nova evolution model. The multiple line systems do not
necessarily indicate the collision between the multi-dimensions flows.

The pair of absorption/emission components $\pm 650$ km s$^{-1}$ 
in Figure \ref{spectrum}(b)
are assigned to the velocity of the shocked shell and correspond to the  
principal absorption/emission line system \citep{mcl42}. 
The blue-shifted component should be in front of the WD,
and the red-shifted one is in the far side. 
The decreasing velocity in the absorption component 1500 $\rightarrow$
640 km s$^{-1}$ as shown in Figures \ref{spectrum.early}(c) and 
\ref{spectrum}(a) correspond to the earliest wind,
i.e., the pre-maximum system. 
The emission of $\sim 1000$ km s$^{-1}$ in Figure \ref{spectrum}(b)
corresponds to the inner wind, which emerged after the optical maximum,
i.e., the diffuse enhanced system. 

\citet{mcl42} wrote that, in classical novae, the velocity of the diffuse 
enhanced system is about twice the velocity of the principal system. 
In the case of V1405 Cas, the inner wind velocity of $\sim -1000$ km s$^{-1}$ 
collide with the earliest wind of $\sim -640$ km s$^{-1}$ (lowest velocity
near optical maximum) to make a shock (the red line in Figure
\ref{trajectory_v1405cas}). 
The resultant shocked shell expands with $\sim -650$ km s$^{-1}$. 
Emission lines from, or absorption lines by, the shocked shell form
the principal system of a nova. 


Our interpretation on the shock formation in V1405 Cas is very similar to
that in the classical novae V1674 her \citep{hac26kv1674her3},
and KT Eri \citep{hac25kw}.  
In these novae, the mass ejection mechanism has been clarified to be
optically thick winds \citep[radiation-pressure-gradient
deep inside of the photosphere, ][]{hac26kv1674her3}.
We may conclude that the mass ejection mechanism is
optically thick winds in V1405 Cas and therefore the shock formation
mechanism is also the same as those in classical novae.



\subsection{day 77-172: shock indication} \label{sec_77.172}

During days 77-132 the H$\alpha$ line shows almost symmetric profile.
The shock component, $\pm 650$ km s$^{-1}$, firstly appeared 
on day 58 in Figure \ref{spectrum}(b) is still alive until day 81
as shown in Figure \ref{spectrum.100}(a).  

There are four optical peaks during day 77-132 (Figure
\ref{v1405cas.comment}), which suggests that
four shocks arose after each optical peak. 
We can see two new pairs of $\pm 850$ km s$^{-1}$ and 
$\pm 1150$ km s$^{-1}$ in Figure \ref{spectrum.100}(a).
We suppose that the velocity of the shocked shell is almost the same, i.e.,
$v_{\rm shock}= v_{\rm p} \sim -850$ km s$^{-1}$, where $v_{\rm shock}$ is
the velocity of the shocked shell and $v_{\rm p}$ is the velocity of
the principal system \citep{mcl42}, and the wind velocity
is also the same, i.e., $v_{\rm wind}= v_{\rm d} = 1100$-$1200$ km s$^{-1}$,
among the four mass ejection episodes, where $v_{\rm wind}$ is the velocity
of the inner wind and $v_{\rm d}$ is the velocity of the diffuse enhanced
system \citep{mcl42}.   Therefore, each absorption trough
seems to be overlapped in Figure \ref{spectrum.100}(a).


The H$\alpha$ profile on day 142, just before the optical minimum, 
shows resemblance to that on days 58-62 in Figure \ref{spectrum}(b), i.e.,   
the locations of the shocked shell and inner wind in Figure \ref{shock}.
The 2D spectrum in \citet{ayd26} shows an increase in the velocity.  
Comparing this H$\alpha$ profile with the shock configuration
in Figure \ref{shock}, we allocate the $\pm 850$ km s$^{-1}$
absorption/emission component to the velocity of shocked shell
(the principal system), and the $\pm 1050$ km s$^{-1}$ emission component 
to the inner wind velocity (diffuse enhanced system).

The H$\alpha$ profile on day 172 shows two components 
at $\pm 1300$ km s$^{-1}$ and $\pm 900$ km s$^{-1}$. 
We suppose that the $\pm 900$ km s$^{-1}$ component corresponds to
the shocked shell in the previous mass ejection episodes while
the $\pm 1300$ km s$^{-1}$ component is the inner wind newly emerging from
the photosphere.

\begin{figure}
\epsscale{1.25}
\plotone{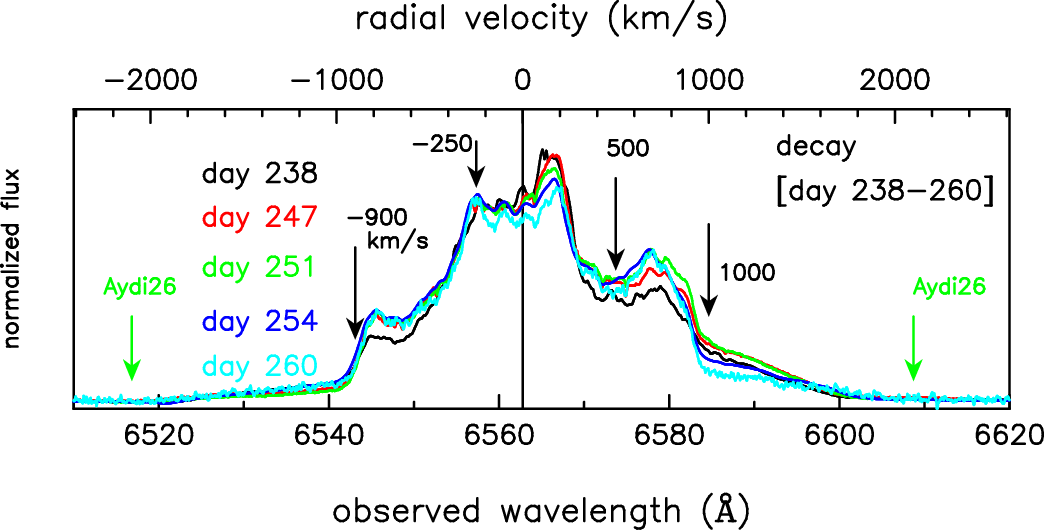}
\caption{Same as those in Figure \ref{spectrum.early}, but on day 238,
247, 251, 254, and 260.  
The green arrows show $\pm 2100$ km s$^{-1}$, the edges of the emission
line with FWZI 4200 km s$^{-1}$ noted by \citet{ayd26}.
}\label{spectrum.200}
\end{figure}

\begin{figure}
\epsscale{1.0}
\plotone{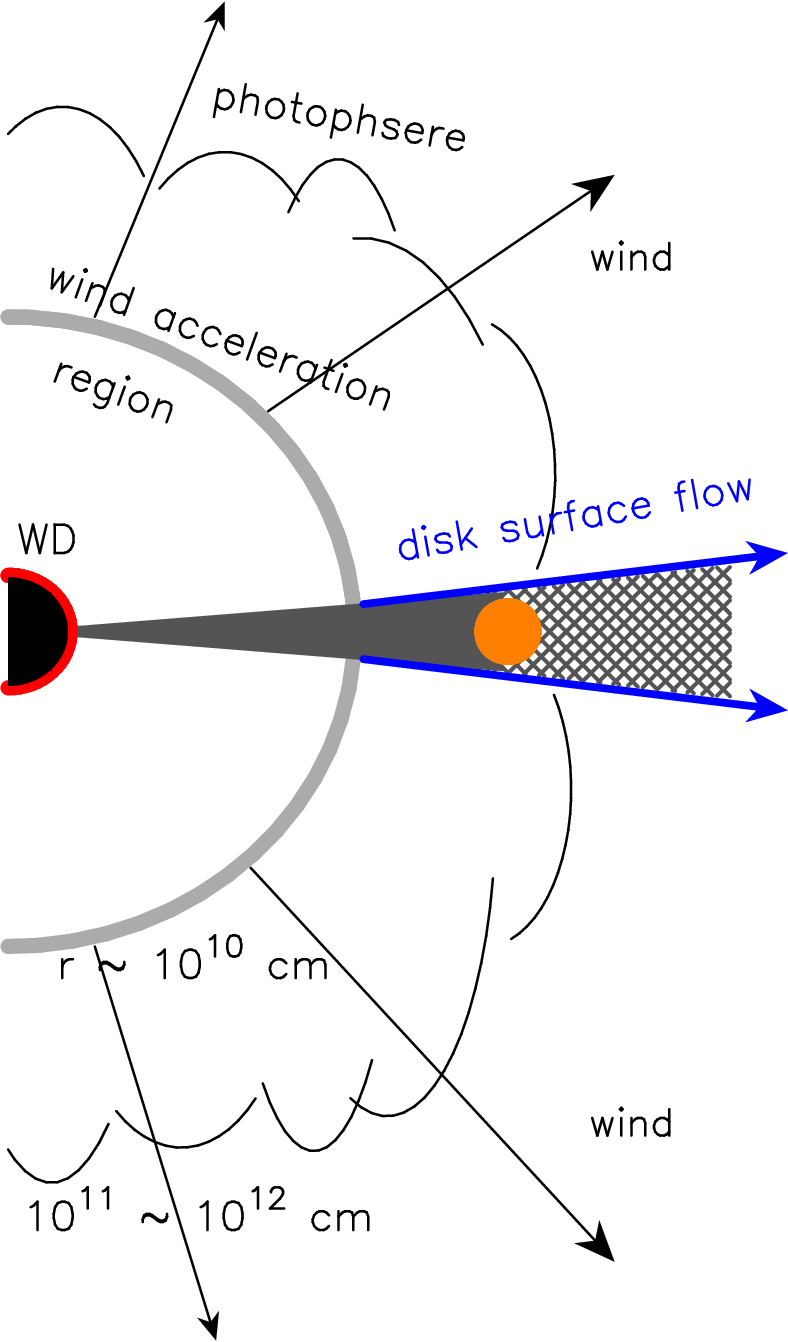}
\caption{
Schematic configurations of a WD envelope and accretion disk
during a nova outburst.  Optically thick winds have an opening angle
avoiding the accretion disk.  Here, we assume that the nova envelope 
is spherically symmetric.   
The gray region describes the acceleration region of 
the optically thick winds \citep{kat94h}.
The envelope is almost static inside the acceleration zone. 
The blue arrows represent the disk surface (boundary layer) flows,
and it has slower outflow velocities than that of wind itself.
}\label{disk_wind}
\end{figure}

\subsection{day 238-260}
\label{sec_225.260}

After day 172, V1405 Cas has experienced four optical peaks with 
similar amplitudes ($\Delta V \sim 1.5$ mag)
until day 225 (Figure \ref{v1405cas.comment}) and 
the line shape changes time to time 
\citep[Supplementary Figures 22 and 23 in ][]{ayd26}.
Figure \ref{spectrum.200} shows H$\alpha$ line 
during day 238 and 260, corresponding to the  
period toward the final stage of metamorphic transition 
before the nova enters the gradual decline phase
(Figure \ref{light.Ne}).

The H$\alpha$ line profiles in Figure \ref{spectrum.200}
show a narrow bright emission component of width $\pm 250$ km s$^{-1}$ 
and wide component of width $\pm 1000$ km s$^{-1}$.
This characteristic profile reminds us the classical nova KT Eri that 
shows similar profile in the H$\alpha$ and \ion{He}{2} lines 
when the ejecta becomes optically thin
\citep[see Figure 3 of ][]{mun14mv}.
U. Munari et al. called this profile the broad pedestal and narrow core.
\citet{hac25kw} supposed that the broader pedestal component
originates from the shocked shell and the narrow core component
comes from the disk surface flow induced by the WD wind.
At this epoch, the wind mass loss rate has much decreased but 
optically thick winds still emerge from the WD photosphere.

Here we assume a similar binary configuration of V1405 Cas 
to KT Eri: the accretion 
disk survived during the nova outburst because
its density is much larger than that of wind itself.
A part of the surface layer of the disk and companion is stripped off 
and flows outward on the orbital plane to make disk surface flow.   

Figure \ref{disk_wind} illustrates the disk surface flow 
which is modified Figure 4 in \citet{hac25kw} to match V1405 Cas. 
The velocity of the disk surface flow is about a half of the wind
velocity if 50\% of the wind matter is mixed into the disk surface matter
and is blown in the disk surface flow.
Assuming that the inclination angle of the binary is about $i=30\arcdeg$
and the wind velocity of $v_{\rm ph}=1000$ km s$^{-1}$, we obtain 
the projected velocity of the disk surface flow is $\sim 250$ km s$^{-1}$.
This corresponds to the velocity width of $\pm 250$ km s$^{-1}$ of
the narrow core component in Figure \ref{spectrum.200}.
      
In this way the spectral profile in day 238-260 can be understood
as the common configuration to the classical nova KT Eri.





\section{Summary of observational properties for mass ejection}
\label{sec_obs.evidence}

Here we summarize the observational properties of mass ejection
in V1405 Cas, which clarify the mass loss mechanism.

\noindent
(1) The color is always constant to be $(B-V)_0=0.13$ during the 
first 100 days, independently of the $V$ brightness, which varies 
up and down by $\Delta V \sim 3$ mag. This strongly suggests that
optical emission is dominated by optically thin free-free emission
(Section \ref{sec_color}).  

\noindent
(2) V1405 Cas shows anti-correlation between the wind velocity 
and optical brightness (Section \ref{sec_MvsV}).  
This anti-correlation is also shown in the metamorphic novae 
V723 Cas and V5558 Sgr. 
 

\noindent
(3) Positive correlation between the optical brightness and angular size 
of the ``emitting photosphere'' in the IR image  (Section \ref{sec_size}). 


\noindent
(4) GeV gamma rays were first detected several days after the optical maximum 
(Section \ref{sec_gammaray}) and not detected before the optical maximum.
Theoretically no shock arises in the pre-maximum phase of a nova because 
the ejecta velocity decreases with time (Section \ref{sec_MvsV}). 
Therefore, a shock itself cannot drive a nova ejection (winds),
but a result of ejection (winds).

These properties are common among many classical novae 
as already mentioned in each subsection. 
Thus, we simply expect that the mass loss mechanism in V1405 Cas 
is essentially the same as that in classical novae, i.e., 
optically thick winds, which are accelerated deep inside the WD
photosphere by radiation-pressure-gradient.

\section{Rationale for metamorphic transition}
\label{section_theory}

\subsection{Metamorphic Transition}

\citet{kat11drag} presented an explanation for the physical mechanism
of metamorphic nova transition.  
In a less massive WD of $M_{\rm WD} \lesssim 0.6 ~M_\sun$,  
the nova outburst begins in a way of hydrostatic expansion. 
The WD envelope expands to a giant star size and gets into a nova outburst. 
If no mass loss occurs, the nova develops a long-lasting flat peak that 
looks like a F-type supergiant because it keeps a giant star size  
for a long time. 
This is the theoretical understanding of flat peak novae such as PU Vul 
and CN Cha \citep{kat11,kat12,kat23,kat26gaia22alz}. 
They are wide binaries and their nova envelope does not reach 
the companion orbit even at maximum expansion. 

A metamorphic nova occurs similarly on a low mass WD but in a close binary.  
In metamorphic novae, a hydrogen-rich envelope of the WD
expands to engulf its companion star because the orbital separation
is as small as a few $R_\sun$ or smaller and the photospheric radius
of the WD envelope reaches several tens $R_\sun$ or more. 
The envelope is disturbed by the companion motion.  
As the companion star revolves many times in the envelope, 
a local disturbance gradually develops over the entire region of 
the envelope.  If the frictional energy input by the companion motion 
and the effect of companion's gravity are taken into account, 
the envelope structure changes from a static envelope to a steady-state
wind envelope \citep{kat11drag}.  
This nonlinear jump through a large potential barrier
is driven by a large perturbation of the companion motion and gravity.  

In the metamorphic nova Gaia22alz, \citet{kat26gaia22alz} showed that  
the wind mass loss started between epoch B and epoch C 
in Figure \ref{overlapp} on a local surface area of the expanding envelope
sphere, and it could gradually extend to a wide area with time. 
V1405 Cas also shows the start of mass loss in the early spectra 
(Figure \ref{spectrum.early}), in which unstable P Cygni absorption trough 
is consistent with a local launch of the wind 
(see Section \ref{sec_MLstart}).  




Thus, we can expect a metamorphic transition that the WD envelope 
changes its structure from a static to a steady-state wind envelope. 
This transition process requires a violent relaxation \citep[a concept
introduced by ][primarily in the study of stellar dynamics]{lyn67},
in which the relaxation process accompanies dynamical oscillations.
This violent relaxation precess corresponds to the multi-peak phase of
metamorphic novae.
After the violent relaxation with substantial mass loss,
the envelope settles down to a steady-state wind structure.



\subsection{Timescale/period between optical peaks}
\label{sec_timescale}

 
A large expansion of the envelope could occur in a dynamical timescale during
the metamorphic transition because of the violent relaxation process.
The timescale of radial motion is the order of the free-fall time,
which is about
\begin{equation}
\tau_{\rm dyn}\sim {R_{\rm ph} \over \sqrt{{GM_{\rm WD}}\over{R_{\rm ph}}}}=
12.5 {\rm ~day},
\label{dyn_timesale} 
\end{equation}
where we adopt the photospheric radius of 
$R_{\rm ph}=$ 65 $R_\sun$ ($4.5 \times 10^{12}$ cm) 
from our 0.6 $M_\sun$ WD model around $M_V \sim -5.3$. 

We plot green vertical lines at every 12.5 days from the first small optical
maximum in the (bottom) panel (b) of Figure \ref{v1405cas.comment}. 
Every bright peak is located close to the green line.
Therefore, the timescale of $\tau_{\rm dyn}$
explains the FWHM time of the first brightest peak,
$(\Delta t)_{\rm FWHM}\approx 10$ days, and also the shortest period between 
the two successive optical peaks (see Figure \ref{v1405cas.comment}(b)). 

It does not mean a periodic up and down motion of matter in the envelope.
Figures \ref{spectrum.early} - \ref{spectrum.200} show that
the H$\alpha$ absorption trough is always negative with 
no indication of cyclic change between a positive and negative value. 
The winds are always blowing outward, which makes a negative absorption
trough in the H$\alpha$ profile. 

This means that each outburst occurs in a dynamical timescale, 
in which the envelope structure is switching between an extended photosphere
with strong winds and a deflated photosphere with weak winds. 
Unfortunately, we cannot calculate such time-dependent 
non-spherically-symmetric evolution with our numerical code 
\citep{kat26gaia22alz}.


\subsection{Orbital Period and Metamorphic Transition}
\label{sec_period}

Figure \ref{5novae} depicts the five metamorphic novae 
in the order of decreasing orbital period. 
Beside a strong resemblance of the light curve shapes, 
we see the trend between the timescale from peak to peak in the multi-peak
phase and the binary period $P_{\rm orb}$:\\
(1) The timescale of large amplitude variations becomes shorter from the
top to bottom, i.e., the shorter the $P_{\rm orb}$ is, the smaller
the time between the bright peaks is. \\
(2) The duration of a violent relaxation phase is shorter for 
a shorter $P_{\rm orb}$, i.e., the relaxation process ends more
quickly in a shorter $P_{\rm orb}$ binary, because the energy input 
rate ($=$the amplitude of perturbation) is larger.

These properties suggest that companion motion is closely related 
with the metamorphosis.  In \citet{kat26gaia22alz}, we suggest 
that the structure change in the envelope begins from a local 
disturbance caused by the companion motion, which gradually 
develops to a complete change in the whole envelope. 
Thus, it is reasonable that, in a longer $P_{\rm orb}$ binary, 
it takes more time until the whole envelope structure metamorphoses
from a static envelope to a complete different envelope of steady state wind. 


In our model in Figure \ref{light.Ne}, the photospheric radius increases 
from $R_{\rm ph}=0.32~R_\sun$ ($M_V=1.1$), to
3.59 $R_\sun$ (epoch B, $t=-0.10$ day), and to 33.0 $R_\sun$
(epoch C, $t=2.8$ day).

The companion star is engulfed by the expanding WD envelope
when the photospheric radius reaches the orbital radius
$R_{\rm orb}=1.28~R_\sun$.
This occurs on $t=-0.39$ day (0.39 days before the discovery) 
as shown by the leftward blue arrow in Figure \ref{light.Ne}.
Here we assume that the binary consists of a 0.6 $M_\sun$ WD and
0.2 $M_\sun$ lobe-filling companion
with an orbital period of $P_{\rm orb}=0.188$ day.

It takes 3.2 days to reach point C since the expanding envelope engulfs
the companion star.  During this period, the companion revolves the WD 
17 times.  It takes another 273 rounds from point C
to the prominent optical peak on $t=54$ day.  These 17+273=290 rounds
may be enough for the WD envelope to metamorphose.

In \citet{kat26gaia22alz}, we estimated these round times for Gaia22alz
with the orbital period of $P_{\rm orb}=1.437$ day.
It takes 51 days since the WD envelope engulfs the companion 
to reach point C ($\log T_{\rm ph}$ (K)=4.0),
during which the companion revolves the WD 35 times.
It takes another 49 rounds from point C
to the first prominent optical peak on $t=177$ day.
These 35+49=84 rounds may be enough to trigger a metamorphosis.
However, this transition may not be completely relaxed. 
Gaia2alz still shows a large amplitude variation in the 
optical decline phase.

\subsection{Common properties to classical novae}
\label{sec_corr_vel}

Many theoretical $V$ luminosity light curves have been calculated
with the free-free emission model \citep{hac06kb, hac20skhs}
and have reproduced observed light curves  
of many classical novae, such as 
V1674 Her, KT Eri, V339 Del, V597 Pup, and SMC Nova 2016-10a 
\citep{kat25v1674her, kat26hsb}, 
V1500 Cyg 1975, V1674 Her 2021, 
CP Lac 1936, CP Pup 1942, V838 Her 1991, V597 Pup 2007, V5583 Sgr 2009\#3,
V5589 Sgr 2012\#1, V1723 Sco 2024, and YZ Ret 2020 
\citep{hac26ksbright, hac26kv1723sco, hac26kyzret}
%
%

The $V$ band free-free emission luminosity is calculated as 
\begin{equation}
L_{V, \rm ff,wind} = A_{\rm ff} ~{{\dot M^2_{\rm wind}}
\over{v^2_{\rm ph} R_{\rm ph}}},
\label{free-free_flux_v-band}
\end{equation}
where $\dot{M}_{\rm wind}$ is
the wind mass-loss rate, $v_{\rm ph}$ is the wind velocity at the
WD photosphere, and $R_{\rm ph}$ is the photospheric radius of the WD 
calculated with their Henyey type evolution code consistently combined with
steady state wind mass loss solutions. 

%



From these nova works, we see that in classical novae, 
(i) the photospheric radius $R_{\rm ph}$ becomes larger as the $V$ 
luminosity $L_V$ increases but becomes smaller as the $L_V$ decreases,
(ii) the photospheric wind velocity $v_{\rm ph}$ becomes smaller as the 
$L_V$ increases, and vice versa.  

These properties are also shown in V1405 Cas, i.e. 
its multiple small outbursts look like a small scale outburst 
of classical novae like V1674 Her having a prominent optical peak.

 


To summarize, the observed properties of the anti-correlation between
the optical $V$ brightness and the wind velocity (and also the temperature),
as well as the correlation between the $V$ brightness and the size of 
the ``emitting photosphere'' in the IR image are the common properties to
classical novae. 
This strongly suggest that the mass loss mechanism of V1405 Cas is  
common to classical novae:  
radiation-driven mass loss as predicted by \citet{fri66}, 
i.e., the optically thick winds.

\begin{deluxetable*}{lllllllllll}
\tabletypesize{\scriptsize}
\tablecaption{Comparison of mass ejection mechanism for V1405 Cas
\label{table_comparison}}
\tablehead{\colhead{} &\colhead{key point} & \colhead{Present work}&\colhead{\citet{ayd26} Nature Astr. 10,271 }
}
\startdata
%
1& applied to   & entire multi-peak phase &  only around a peak on day 54\\
2& mass ejection &  continuous (\S\ref{sec_color})& distinct flows\\
&        & single mechanism (optically thick winds)  &five mechanisms of puffed-up, weak wind, \\
& & & massive wind, fast wind, and binary motion\\
3& mechanism of multiple peaks & metamorphic transition (violent relaxation) &( not specified)\\
4& driving force of mass ejection & optically thick winds \citep{kat94h} & (uncertain) + binary motion (no details)\\
 &                           & driven by continuum-radiation-pressure-gradient & \\
5&reason of optical peak &  increase in $\dot M_{\rm wind}$ (\S\ref{sec_corr_vel})& (no explanation)\\
6&shock formation & increase in the velocity (\S\ref{sec_gammaray})& collision of two flows (no details) \\
7& clear edge of IR source on day 53& increase in $\dot M_{\rm wind}$ (Equation (\ref{free-free_flux_v-band})) & delayed mass ejection (details uncertain)\\
8& observational support of explanation  &   &\\
 & emission line (FWZI 4200 km/s) & -- & no line?: anti-evidence of fast wind\\
 & $(B-V)_0\approx 0.13$        & evidence of free-free emission (\S\ref{sec_color})& anti-evidence for distinct flows (\S\ref{sec_color})\\
 &  $L_V$ vs. $v_{\rm ph}$: anti-correlation  & optically thick winds (\S\ref{sec_MvsV})& --\\
& shrink of IR source  &            optically thick winds (\S\ref{sec_corr_vel}, \S\ref{sec_size})&ejecta expansion (no details)\\
 & evidence of shock (except $\gamma$-ray)& multiple line systems (\S\ref{sec_colorVR}, \S\ref{sec_51.70}, \S\ref{sec_77.172}) &--\\
\enddata
\end{deluxetable*}


\section{Multiple Outflows and Delayed Mass Ejection proposed by 
  E. Aydi et al. (2026)} 
  \label{section_Aydi}

In the paper entitled ``Multiple outflows and delayed ejections revealed
by early imaging of novae,'' \citet{ayd26} discussed the mass ejection
in V1405 Cas.  Although our analysis is largely based on their observational
data, we reached a very different interpretation for the mass ejection
mechanism.  Here, we discuss the reason of the  different interpretations 
between the present work and \citet{ayd26}.

\citet{ayd26}'s explanation on V1405 Cas is summarized as follows:
The IR image taken on day 53 (near the optical peak) 
show the diameter of $0.99 \pm 0.02$ milliarcsecond (mas), corresponding  
to the radius of 0.85 AU (=184 $R_\sun$)
with the Gaia distance of 1.73 kpc.  
This radius is much smaller than the expected distance (23 AU or 46 AU) 
if the ejecta moved with the velocity 700 or 1500 km~s$^{-1}$ during 53 days. 
Here, 700 and 1500 km~s$^{-1}$ are the velocities of the absorption
troughs in the H$\alpha$ P Cygni profile (see Supplementary Figure 20
or Figures \ref{spectrum.early} and \ref{spectrum}). 

Assuming that the size of the IR source to be close to 
the photospheric radius of the ejecta, they concluded that
the envelope matter ejected before day 53 is negligible
and does not contribute to the IR source brightness.
The matter ejected in a short period just before day 53 
makes an optically thick sphere corresponding to the bright IR source
on day 53. 


The third IR image taken on day 65 shows a smaller angular size 
about half the source image on day 53. 
As shown in Figure \ref{v1405cas.comment}, 
this epoch corresponds to the first gamma-ray detection in V1405 Cas
\citep{bus21},
which indicates the presence of a shock.  \citet{ayd26} wrote
``After the first peak, a broad emission emerges with a full width of
zero intensity (FWZI) extending to around 4200 km s$^{-1}$ 
(i.e., wings extending to around 2100 km s$^{-1}$ on each side)''
in their Supplementary Material.
The authors reported that this line continues from day 58 
until at least day 260 
\citep[see Supplementary Figures 20 - 23 of ][]{ayd26}.

Based on these analysis, \citet{ayd26} explained the mass outflow phenomena 
of V1405 Cas as follows:  \\
(1) In the pre-maximum phase, the envelope is in a quasi-static,
puffed up state. Only its small part ($<5 \%$) is lost via winds. 
The authors suggested binary motion for additional driving 
force for mass loss.  \\
(2) After day 53, a fast wind (FWZI: 4200 km~s$^{-1}$) launched 
pushing through the puffed-up envelope.
The authors again suggested the binary motion to help expelling the envelope
and to reduce the IR angular size. \\
This is the essence of ``delayed and multiple mass ejection.'' 

We examined their working hypotheses (1) and (2) and found several problems: 
Their study is limited to first 70 day phenomenon 
associated to the IR source around the brightest optical peak,
although the whole outburst lasts $> 800$ days with dozen peaks. 
They suggested many outflow mechanisms for the single optical peak on 
day 54, 
i.e., (a) a puffed-up envelope, 
(b) weak winds suggested by the P Cygni profile before day 54, 
(c) a massive outflow that made a clear IR image on day 54, 
(d) a fast wind suddenly appears after the optical peak, 
in addition to (e) the binary motion.  

Although \citet{ayd26} presented rich observations including their 
own spectra, colors, and IR images in addition to the photometry
and high energy observation, they did not indicate how these observational
data are related with these five mass ejection mechanisms.  
On the other hand, we propose a single mass ejection mechanism from 
the constant $(B-V)_0$ color evolution (Section \ref{sec_corr_vel}).


\citet{ayd26} suggested a role of binary motion 
on mass ejection many times, but 
did not show observational evidence of binary motion in their data.
The companion star, located at the distance of $1.3 ~R_\sun$ from the WD, 
is engulfed as early as in the pre-discovery phase (see Figure \ref{light.Ne}). 
They supposed that the companion takes a certain role for such mass ejection, 
i.e., the puffed-up envelope could kept a large size of $184~R_\sun$ 
until day 54 (from the IR image), but suddenly lost its large part 
outside of $> 90~R_\sun$, in a short time between day 54 and day 66. 
They show no observational indication that the companion 
at $1.3 ~R_\sun$ could help such sudden and strong mass ejection.

\citet{ayd26} regard that the FWZI 4200 km s$^{-1}$ emission component 
appears after the optical peak $t\sim 55$ day.
They indicate the edge of the emission line 
of FWZI =4200 km~s$^{-1}$ in the H$\alpha$ profiles on/after 
day 58 \citep[Figure 2 and Supplementary Figures 20-23 of ][]{ayd26}, which 
we also indicate in our Figures \ref{spectrum}, 
\ref{spectrum.100}, and \ref{spectrum.200}.
%
Although it is the key for their ``delayed and multiple mass ejection,'' 
we found no indication of such emission edge in their spectra.  
Also no such high velocity component can be found in Figures 8 and 9 of 
\citet{val23} and Figure 4 of \citet{hab26}. 
We conclude that the broad emission line of FWZI =4200 km~s$^{-1}$ 
\citep{ayd26} does not exist
in the metamorphic transition phase of V1405 Cas.

Table \ref{table_comparison} summarizes the differences between   
the present work and \citet{ayd26}.  
Each related Section is given by the section number (\S) in the parentheses. 
Our metamorphic transition explains entire phase of large amplitude variation 
with a single mass-loss mechanism of optically thick winds. 
On the other hand, E. Aydi et al. explained only the brightest optical peak
on day 54 with five mass loss mechanisms, (a)-(e) listed above. 
It is unknown whether the same set of processes could occur 
in every time at the following dozen optical peaks.


As summarized in Table \ref{table_comparison}, 
our metamorphic transition scenario 
explains most of the observational features. 
The optically thick winds continuously emerge from the WD photosphere
throughout the nova outburst, but the wind mass loss rate $\dot M_{\rm wind}$ 
varies time to time. Shock wave(s) always exist after the prominent 
peak on day 54 until the optically thick winds completely stop.

When $\dot M_{\rm wind}$ is increasing, both
the photospheric radius $R_{\rm ph}$ and $V$ band free-free luminosity 
$L_{V,\rm ff,wind}$ are also increasing (Section \ref{section_theory}).
Thus, the optically thick winds in a nova naturally explain
such large variations in the physical properties of a nova including
the IR source radius.



\section{Conclusion}
\label{section_conclusion} 

We analyzed observational properties of the very slow nova V1405 Cas 
in the literature from the viewpoint of the metamorphic transition. 
Our results are summarized as follows: \\

\begin{enumerate}
 
\item V1405 Cas shows common properties in the light curve 
  and spectral evolution among the very slow novae
  HR Del, V723 Cas, V5558 Sgr, and Gaia22alz. 
  They are all the metamorphic novae. 
\item We specify the properties in V1405 Cas as follows: \\
(1) The orbital period is 0.188 day, \\
(2) constant $(B-V)_0=0.13$ throughout the metamorphic transition 
(multi-peak) phase,\\ 
(3) anti-correlation between the $V$ brightness $L_V$
   and velocity $v_{\rm ph}$,\\ 
(4) correlation between the $L_V$ and angular size of IR source, \\
(5) indications of a shock: gamma-ray emission, sudden increase in the
   color $(V-R)_0$ against constant color $(B-V)_0$, 
   and the line profile change on days 58 - 62.\\
(6) H$\alpha$ absorption troughs indicate that shock waves 
   always exist after the prominent peak at least until day 230. 
\item The above properties of (2), (3), and (4) indicate that the mass
ejection mechanism in V1405 Cas is the optically thick winds. 
Matter is accelerated by radiation-pressure-gradient deep inside 
the WD photosphere \citep{fri66}.
This is the same mechanism as in classical novae. 
\item No shock was detected before the prominent optical peak,
but a shock arose several days after the optical peak. This is consistent
with the trend of wind velocity that decreases with time
before the optical peak. 
In such a case the wind trajectories diverge, i.e., the ejecta expands, 
and no shock arises.  
This simply implies that a shock itself is not a driving force of
mass ejection in V1405 Cas.  
\item 
We analyzed H$\alpha$ spectra observed by \citet{ayd26}, and 
identified the principle, diffuse enhanced, and pre-maximum velocity
systems, which clarify the geometrical configuration
of the shock and inner wind (Figure \ref{shock}). 
\item 
We summarize the differences between our metamorphic nova scenario and
``delayed mass ejection'' and ``multiple mass ejection'' scenario presented by
\citet{ayd26}.  The observed data support our metamorphic nova scenario
rather than \citet{ayd26}'s scenario.
\end{enumerate}

\begin{acknowledgments}
We are grateful to the anonymous referee 
for useful comments that improved the manuscript.
We acknowledge with thanks the variable star observations
from the AAVSO International Database contributed by
observers worldwide and used in this research.
\end{acknowledgments}

\facilities{AAVSO, ASSAS-SN, CBAT}




\end{document}